\documentclass[a4paper,11pt]{article}
\pdfoutput=1 

\usepackage{jheppub} 
\usepackage{amsmath}
\allowdisplaybreaks[4]
\usepackage{amssymb}
\usepackage{euscript}
\usepackage{color}
\usepackage{tensor}
\usepackage{amsthm}

\usepackage{graphicx,subcaption}
\usepackage{float}
\usepackage{needspace}
\usepackage{mathtools}
\usepackage{pgfplots}
\pgfplotsset{compat=1.15}
\usepackage{mathrsfs}
\usetikzlibrary{arrows}

\usepackage{hyperref}
\hypersetup{colorlinks=true,allcolors=blue}

\usepackage[most]{tcolorbox}
\tcbuselibrary{skins, breakable, theorems}

\usepackage[header,title,page,titletoc]{appendix}
\usepackage[T1]{fontenc} 
\usepackage[numbers]{natbib}
\usepackage{pifont}

\newcommand{\arctanh}{\text{arctanh}}

\newcommand{\arccosh}{\text{arccosh}}

\newcommand{\be}{\begin{equation}}
\newcommand{\ee}{\end{equation}}

\definecolor{browna}{rgb}{0.76,0.72,0.65}
\definecolor{brownb}{rgb}{0.71,0.69,0.65}
\definecolor{SpringGreen}{rgb}{0.95,0.97,0.95}
\definecolor{OliverGreen}{rgb}{0.09,0.34,0.09}
\definecolor{LeftGreen}{rgb}{0.13,0.54,0.13}

\newtcbtheorem[no counter]{theorem}{Theorem}{
	enhanced,
	sharp corners,
	attach boxed title to top left={
		yshifttext=-1mm
	},
	colback=white,
	colframe=browna,
	fonttitle=\bfseries,
	boxed title style={
		sharp corners,
		size=small,
		colback=browna,
		colframe=browna,
	}
}{thm}

\newtcbtheorem[no counter]{Example}{Example}{
	enhanced,
	sharp corners,
	attach boxed title to top left={
		yshifttext=-1mm
	},
	colback=white,
	colframe=brownb,
	fonttitle=\bfseries,
	coltitle=white,
	boxed title style={
		sharp corners,
		size=small,
		colback=brownb,
		colframe=brownb,
	}
}{exm}

\newtcbtheorem{myclaim}{Claim -- }
{    coltitle=OliverGreen,
	colback=SpringGreen,    colframe=LeftGreen,    detach title,    boxrule=0pt,    leftrule=2pt,    attach title to upper,    sharp corners,    left=1mm,}
{claim}

\usepackage{tikz}
\usetikzlibrary{arrows,arrows.meta,intersections, calc,positioning,decorations.pathreplacing,decorations.pathmorphing,shapes}
\usetikzlibrary{patterns}
\usetikzlibrary{decorations.markings}
\usetikzlibrary{knots}

\definecolor{browna}{rgb}{0.76,0.72,0.65}

\makeatletter
\renewcommand{\@fpheader}{}
\makeatother

\title{Topology Change and Black Hole Interior Volume in Penington--Witten Gauge}

\author{Masamichi Miyaji$^1$,~Kotaro Shinmyo$^2$,~Shunta Takahashi$^{3,4}$ and~Yusuke Taki$^2$}

\affiliation{$^1$ \it RIKEN Center for Interdisciplinary Theoretical and Mathematical Sciences (iTHEMS),
RIKEN, 2-1 Hirosawa, Wako, Saitama, 351-0198, Japan}
\affiliation{$^2$ Yukawa Institute for Theoretical Physics, Kyoto University, Kyoto, 606-8267, Japan}
\affiliation{$^3$ Perimeter Institute for Theoretical Physics, Waterloo, Ontario N2L 2Y5, Canada}
\affiliation{$^4$ Department of Physics and Astronomy, University of Waterloo, Waterloo, Ontario N2L 3G1, Canada}

\abstract{We study the effects of topology change on black hole interiors by constructing an isometric map from the boundary thermal states to the bulk Hilbert space using the Penington–Witten (PW) gauge. In a spacetime with topology change, different spatial slices can represent the same physical state, even when their topologies differ. Infinitely many such choices of slice must be accounted for when constructing the bulk resolution of identity and bulk observables. The PW timeslice is relevant since it has the minimal total length among the admissible geodesic candidates, removing the above gauge redundancies and allowing us to construct the bulk resolution of identity.
We compute the conditioned wavefunctions through genus one using the Weil–Petersson volume of the region in moduli space where the chosen timeslice is minimal.
Once a PW timeslice is selected, we define the interior volume as the length $L_{\mathrm{con}}$ of its open
component, which joins the asymptotic boundaries.
In the leading boundary WKB approximation, the disk contribution is $T$.
In this approximation, the time-averaged length through genus one at large microcanonical energy $E$ and late times is
\begin{align*}
\overline{\langle L_{\mathrm{con}}\rangle}
&=
T-\frac{e^{-2S_0}}{30E}T^5,
\end{align*}
where $T:=2\sqrt{E}\,t-\log(4E)$ is the renormalized semiclassical interior volume, and the overline for time-average on rapid oscillations. This result implies that the effects of topology change become significant at $t=O(e^{S_0/2})$, well before the Heisenberg time $T_{\mathrm H}=O(e^{S_0})$.
The $T^5$ dependence differs from the $T^3$ correction obtained from the boundary Krylov state complexity, suggesting a correspondence with novel probe for late time chaotic dynamics.}

\numberwithin{equation}{section}

\begin{document}
    \begin{flushright}
        RIKEN-iTHEMS-Report-26 \\
        YITP-26-177
    \end{flushright}
	\maketitle
	\flushbottom

\section{Introduction} \label{sec:intro}

One of the most important formulas in quantum gravity is the Bekenstein–Hawking entropy
formula $S_{\rm BH}=A/(4G_N)$, which states that the black hole entropy is classically given by the area of the event horizon, and therefore black hole density of state is finite \cite{Bekenstein:1973ur,Hawking:1974sw}.
The finiteness of the black hole entropy implies that there are corresponding black hole microstates which are indistinguishable by semiclassical gravity.
If the black hole evaporates completely into thermal Hawking radiation, information about its initial microstate appears to be lost, giving rise to the black hole information paradox \cite{Hawking:1974sw}.
The understanding of the BH microstates has been advanced by D-brane state counting \cite{Strominger:1996sh} as well as the discovery of AdS/CFT correspondence \cite{Maldacena:1997re, Gubser:1998bc, Witten:1998qj}.
In AdS/CFT, the microscopic BH energy spectrum can be diagnosed by various late-time observables, including correlation functions in the eternal black hole and the spectral form factor, where Euclidean wormholes in the gravitational path-integral (GPI) plays a crucial role \cite{Saad:2018bqo, Saad:2019pqd}.
Furthermore, in order to reproduce the Page curve \cite{Page:1993wv} for the entanglement entropy of the Hawking radiation, it is enough to include Euclidean wormholes into the gravitational replica trick  \cite{Penington:2019npb,Almheiri:2019psf,Almheiri:2019hni,Penington:2019kki,Almheiri:2019qdq}.
The inclusion of such Euclidean wormholes is best understood in low-dimensional gravity, in particular JT gravity \cite{Jackiw:1984je,Teitelboim:1983ux,Henneaux:1985nw,Kummer:1996hy,Lemos:1996bq,Grumiller:2002nm,Almheiri:2014cka,Maldacena:2016upp,Engelsoy:2016xyb,Kitaev:2018wpr,Yang:2018gdb}, where the above Euclidean wormhole calculations can be performed explicitly \cite{Saad:2018bqo, Saad:2019lba, Saad:2019pqd}.
Its sum over Euclidean topologies reproduces the genus expansion of a matrix integral, which computes ensemble averages over boundary Hamiltonians. This connection suggests that the inclusion of higher topology corresponds to taking into account the finite density of states via $1/N$ expansion.

The question we will ask in this paper is to understand how this finite density of states is encoded in the Hilbert space of black hole interior, and to establish corresponding observables, where the prime example is given by the volume of maximal volume slice.

The volume of a maximal volume timeslice in a two-sided black hole grows linearly at late boundary times eternally in semiclassical gravity \cite{Hartman:2013qma,Susskind:2014complexity,Stanford:2014jda,Susskind:2020wwe}.
This linear growth of the interior has motivated several proposed boundary descriptions.
The volume$=$complexity
conjecture relates the maximal volume to the computational complexity of the time-evolved thermofield double \cite{Susskind:2014complexity,Stanford:2014jda}.
Other proposals include Liouville action from path-integral optimization \cite{Caputa:2017urj,Caputa:2017yrh,Boruch:2021hqs}, the information metric for a marginal deformation \cite{Miyaji:2015woj,Miyaji:2016fse}, or the gravitational action of the Wheeler--DeWitt patch \cite{Brown:2015bva,Brown:2015lvg,Goto:2019whichaction}.
One remarkable outcome was the confirmation of linear growth of complexity followed by saturation occurs in models of random quantum circuits \cite{Brandao:2019sgy,Haferkamp:2021uxo,Oszmaniec:2022srs}.
However, it is important to note that various bulk observables also grow linearly \cite{Belin:2021bga,Belin:2022xmt,Jorstad:2023kmq}, whenever the matrix elements of the exponentiated observables have the pole structure
specified in Ref.\,\cite{Miyaji:2025jxy}.
Thus the linear growth alone cannot identify the boundary dual of a particular geometric length.

A more direct connection to length arises for the spread complexity of a state, the mean index in the basis obtained by orthogonalizing successive powers of the Hamiltonian acting on the initial state \cite{Balasubramanian:2022tpr}.\footnote{
For reviews of Krylov complexity see Refs.\,\cite{Nandy:2024htc,Rabinovici:2025otw}.
An application to black hole state counting in three-dimensional anti-de Sitter gravity is given in Ref.\,\cite{Balasubramanian:2026azk}.}
In the JT limit of the double-scaled Sachdev--Ye--Kitaev (SYK) model, states with a fixed number of open chords form this Krylov basis for the infinite-temperature thermofield double of the low-energy Hamiltonian.
After matching the normalization of spread complexity to that of the renormalized bulk
length, the spread complexity of this state equals the two-sided length on the disk \cite{Lin:2022rbf,Rabinovici:2023yex}.
The tridiagonal Hamiltonian describes the spreading of the state in the Krylov basis. In
random matrix models, this representation relates that spreading to spectral correlations \cite{Balasubramanian:2022dnj,Balasubramanian:2023kwd,Erdmenger:2023wjg}. The same representation can be constructed explicitly in double-scaled SYK \cite{Nandy:2024zcd}.
With a matter insertion, both the operator complexity and the spread complexity of the perturbed state admit a length interpretation \cite{Ambrosini:2024length}.
Whether the disk identification extends to higher genus depends on how the length is defined there.

The spatial slices used to define the length also enter the construction of bulk states, their
gravitational inner product, and the resolution of identity.
At fixed topology, the Hamiltonian constraint generates timelike deformations of a spatial slice that leave its asymptotic boundary fixed \cite{DeWitt:1967yk,Hartle:1983ai}.
BRST quantization and group averaging implement the constraints in the construction of physical states \cite{Fradkin:1975cq,Batalin:1977pb,Henneaux:1992ig,Marolf:1995cn,Hartle:1997dc,Marolf:2000iq}.
The construction of the resolution of identity at \emph{any appropriate class of timeslices} can be done using canonical quantization \cite{Held:2024rmg, Held:2025mai} or by direct gravitational path-integral by taking the boundary diffeomorphism gauge symmetry into account \cite{Miyaji:2026zon}.
At the dS asymptotic boundary, this boundary gauge symmetry reduces to $\text{Diff}\times\text{Weyl}$ symmetry \cite{Cotler:2023eza, Cotler:2024xzz, Cotler:2025gui}.

Let us explain three approaches to construct the black hole interior volume.
The first approach is to consider the generating function of geodesic length, summing over all simple geodesics between the two boundary points on each Euclidean surface~ \cite{Iliesiu:2021ari, Iliesiu:2024cnh, Blommaert:2024ftn, Miyaji:2025yvm, Miyaji:2025jxy, Sato:2025baby, Preskill:2026guv}.
For a positive regulator $\alpha$, the generating function has the form
\begin{equation}\label{eq:geodesic-length-generating-function}
  \frac{1}{Z}\int [Dg]\,e^{-S[g]}
       \sum_{\eta_{\mathcal{M}}:\,p\to q}^{\rm simple} e^{-\alpha\ell(\eta_{\mathcal{M}})} .
\end{equation}
The path-integral measure $[Dg]$ represents sums over topologies and integrates over metrics and dilatons modulo diffeomorphisms, and $S[g]$ denotes the JT action \eqref{eq:JT-action}.
Here $Z$ is the partition function with the same boundary conditions, and $\ell(\eta_{\mathcal{M}})$ is the renormalized length of connected geodesic $\eta_{\mathcal{M}}$ in the geometry $\mathcal{M}$.
The expectation value of the length observable can be obtained by differentiating eq.\,\eqref{eq:geodesic-length-generating-function} with respect to $\alpha$, but it diverges because the nonperturbative length states \cite{Iliesiu:2024cnh} are overcomplete \cite{Miyaji:2024ity, Miyaji:2025yvm}.
Under the prescription in which one drops this divergent constant, the length grows linearly as in the semiclassical theory and saturates on the scale of the Heisenberg time $T_{\rm H}=2\pi\bar\rho(E)$, where $\bar\rho(E)$ is the averaged spectral density.
However, its generalization to other observables such as time-shift does not even reproduce semiclassical behavior \cite{Miyaji:2025yvm}, and thus rigorous treatment of the over-completeness was realized to be inevitable.
Nonetheless, we can still probe the bulk topology change keeping $\alpha$ finite, which is called length generating function.
In the regime of semiclassical linear length growth, the generating function decays exponentially in time. At later times, contributions from shorter geodesics modify this decay, and
the generating function develops a ramp followed by a plateau on the Heisenberg time scale \cite{Miyaji:2025yvm,Sato:2025baby,Miyaji:2025jxy}, in parallel with the two-point function \cite{Blommaert:2022lbh,Saad:2022kfe}.

The second approach is to consider the length of connected geodesic timeslice which is shortest in the spacetime \cite{Stanford:2022fdt}.
They found a probability of order $t^2 e^{-2S(E)}$ for a transition to a white hole (contraction) through emission of a baby universe, with $S(E)$ the microcanonical entropy, thus the relevant timescale is again the Heisenberg time.
On the other hand, it was pointed out by Ref.\,\cite{Penington:2023dql} that such timeslice does not give the bulk resolution of identity.
It is therefore highly non-trivial to connect the length above with an expectation value of some bulk operator.

A third approach defines microscopic operators for a given boundary Hamiltonian.
Using the non-perturbative but over-complete length basis of Ref.\,\cite{Iliesiu:2024cnh}, and through Gram-Schmidt orthogonalization, it was proposed that such microscopic operator corresponds to a length operator \cite{Miyaji:2024ity,Balasubramanian:2024lqk,Miyaji:2025ucp}.
The construction agrees with the Krylov state complexity of the ETH matrix model for DSSYK model and JT gravity as its limit \cite{Miyaji:2025ucp}.
Similar but independent reconstruction uses action-angle variables and the microscopic spectrum \cite{Akers:2025reconstruction}.
In this approach, although the boundary operator realization is unambiguous, the bulk geometric picture of the Gram-Schmidt orthogonalization is far from clear.
Nonetheless, the length expectation value calculated in Ref.\,\cite{Miyaji:2024ity} reports exact matching up to $O(1)$ coefficient with the result of Ref.\,\cite{Stanford:2022fdt}, suggesting potential connection.

\begin{figure}[t]
    \centering
    \resizebox{\textwidth}{!}{\includegraphics{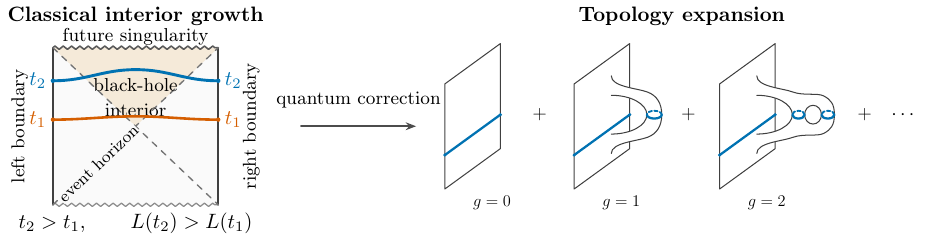}}
    \caption{Spatial slices of a two-sided black hole at two boundary times (left) and the topology expansion of the gravitational path integral (right).
    The blue curves depict the slices, with hidden portions dashed.
    A handle represents the emission and reabsorption of a baby universe.}
    \label{fig:interior}
\end{figure}

In this paper, we construct the wavefunctions of the Penington--Witten (PW) prescription \cite{Penington:2023dql} in JT gravity and use them to compute how a handle changes the growth of the black hole interior volume.
With the two boundary points held fixed, the PW prescription selects the geodesic cut of minimal total renormalized length among those that separate the two boundary arcs.
At genus one the cut consists of an open geodesic joining the boundary points, possibly accompanied by a closed geodesic.
The construction of PW wavefunction allows us to construct the isometric map $W$ from the boundary to the bulk \cite{Penington:2023dql}.
The Penington--Witten prescription can be understood as the bulk gauge fixing under topology changing gauge transformation. Note that real-time topology changing process is described via complexified geometry without singularity \cite{Louko:1995jw,Usatyuk:2022afj,Blommaert:2023vbz}.

Our first main result is the explicit determination of the PW wavefunctions. PW timeslice minimizes the total length including those of closed universe in addition to open timeslice anchored from the boundary. The nice feature of PW wavefunction is that it can be sewn at PW timeslice, and the full partition function can be reproduced. The PW wavefunction is prepared by a \emph{conditioned} gravitational path integral, holding the cut fixed and integrating over geometries in which no competing cut has smaller total length. To this end, we explicitly determine the regions of moduli space selected by this condition and compute their Weil--Petersson volumes \cite{wolpert1985weil,  Mirzakhani:2007simple}. This construction allows us to obtain an isometry $V$ from the boundary Hilbert space to the bulk Hilbert space. Inserting bulk open geodesic length $L_{\mathrm{con}}$, we can obtain its boundary counterpart via $V^\dagger L_{\mathrm{con}}V $.

Our second main result is the leading late-time genus-one correction to the averaged open length.
We fix the mean energy $E$ of the bra and ket, with their energy difference conjugate to the boundary time $t$.
At large $E$ and late times, the disk length in the leading WKB approximation for the boundary wavefunctions is $T=2\sqrt E\,t-\log(4E)$.
In the ribbon-graph approximation after time average on rapid oscillations, we find
\begin{equation}
    \label{eq:intro-PW}
    \overline{\delta\langle L_{\mathrm{con}}\rangle}_{1,\mathrm{rg}}
    \sim -\frac{e^{-2S_0}}{30E}\,T^5 .
\end{equation}
Here $e^{-2S_0}$ is the weight of one handle relative to the disk.
The negative term comes from cuts with a closed universe.

The magnitude of the correction relative to the semiclassical length is $e^{-2S_0}T^4/(30E)$.
The extrapolated genus-one correction is comparable to the disk term at $T\sim E^{1/4}e^{S_0/2}$, or $t\sim E^{-1/4}e^{S_0/2}$.
At fixed large $E$, this scale is parametrically earlier than the Heisenberg time at which the length obtained by summing over simple geodesics saturates \cite{Iliesiu:2021ari}.
The coefficient in Eq.~\eqref{eq:intro-PW} also provides a test of a proposed relation to boundary Krylov complexity when the two observables are evaluated with the same state preparation and energy average.

Section~\ref{sec:PW-construction} defines the PW cut and the conditioned wavefunctions.
Section~\ref{sec:connected-geodesic-observable} expresses the averaged open length in terms of the two cut sectors.
Section~\ref{sec:one-boundary} evaluates the restricted volume and the length correction and checks the thermal sewing relation.
Section~\ref{sec:discussion} discusses the boundary interpretation.
Appendices~\ref{subsec:PW-minimal-geodesic} and~\ref{sec:graph-counting-genus-one} derive the minimality conditions in hyperbolic geometry and in the ribbon-graph limit, respectively.
Appendix~\ref{app:finite-b-moments} gives the open geodesic length and the thermal sewing relation without ribbon graph approximation.

\paragraph{Note added.}
We thank the authors of Ref.\,\cite{stanford2026new} for coordinating submission.

\section{Penington--Witten gauge and conditioned-GPI}
\label{sec:PW-construction}

In this section, we explain the Penington--Witten (PW) prescription of geodesic timeslice, and define the volume of the interior timeslice which connects two asymptotic boundary points.

\subsection{JT gravity and conventions}
        \label{subsec:JT-action}
            Before proceeding to the PW prescription, let us recap the JT gravity \cite{Jackiw:1984je, Teitelboim:1983ux} and its topology expansion in the path integral.
            On a smooth 2D Euclidean surface $M$, possibly with asymptotic boundaries, the JT action is\footnote{We set the curvature radius to one and absorb Newton's constant $G_N$ into the dilaton $\phi$.}
            \begin{align}
                \begin{aligned}
                    I_{\mathrm{JT}}:=&-S_0\underbrace{\Big(\frac{1}{4\pi}\int_M d^2x\,\sqrt{g}\,R+\frac{1}{2\pi}\int_{\partial M} du\,\sqrt{h}\,K\Big)}_{\chi(M)} \\[0.1em]
                    &\qquad\qquad\qquad\quad-\frac{1}{2}\int_M d^2x\,\sqrt{g}\,\phi(R+2)-\int_{\partial M}du\,\sqrt{h}\,\phi(K-1).
                \end{aligned}
                \label{eq:JT-action}
            \end{align}
            Here $R$ is the bulk scalar curvature, $g$ and $h$ are the determinants of the bulk and induced boundary metrics, and $K$ is the extrinsic curvature with respect to the outward normal.
            By the Gauss-Bonnet theorem, the first two terms (Einstein-Hilbert terms) add up to the Euler number $\chi(M)$ of the underlying surface $M$.
            The term $-1$ in $K-1$ subtracts the asymptotic boundary divergence.
            At the boundary we impose
            \begin{equation}
                \label{eq:JT-boundary-conditions}
                h_{uu}=\epsilon^{-2},\qquad \phi\big|_{\partial M}=\frac{1}{2\epsilon},\qquad \epsilon\to0,
            \end{equation}
            where $u$ is renormalized boundary time and $\epsilon$ is the cutoff.
            The dilaton normalization follows Ref.\,\cite{Stanford:2022fdt} and fixes the energy convention used below.

            The quantum theory is defined by a path integral over the metric and dilaton with weight $e^{-I_{\mathrm{JT}}}$.
            For one asymptotic boundary with Euclidean time $u$ of period $\beta$, this defines the partition function
            \begin{equation}
                \label{eq:JT-path-integral}
                Z(\beta)=\int\frac{\mathcal{D}g_{\mu\nu}\,\mathcal{D}\phi}{\operatorname{Diff}(M)}\,e^{-I_{\mathrm{JT}}}.
            \end{equation}
            Here, $\beta$ is the renormalized boundary length, with regulated circumference $\beta/\epsilon$.
            The integral is performed under the boundary condition \eqref{eq:JT-boundary-conditions}, with configurations related by diffeomorphisms counted only once.
            The dilaton term in the action \eqref{eq:JT-action} imposes $R=-2$, so the metric integral reduces to an integral over hyperbolic surfaces.

            Now, such surfaces $M$ are given by genus-$g$ Riemann surfaces with one asymptotic boundary of length $\beta$, whose Euler number is $\chi(M)=1-2g$.
            With the topological factor written explicitly, the path integral \eqref{eq:JT-path-integral} takes the form
            \begin{equation}
                \label{eq:JT-genus-expansion}
                Z(\beta)=e^{S_0}\sum_{g=0}^{\infty}e^{-2gS_0}Z_g(\beta)=e^{S_0}\Bigl(Z_0(\beta)+e^{-2S_0}Z_1(\beta)+e^{-4S_0}Z_2(\beta)+\cdots\Bigr),
            \end{equation}
            where $Z_g(\beta)$ is the fixed-genus path integral without the topological factors.
            Each additional handle thus carries a relative weight $e^{-2S_0}$, which is small for large $S_0$.
            Further background on JT gravity and its path integral can be found in the comprehensive review \cite{Mertens:2022irh}.

            The factors $e^{-2gS_0}$ do not by themselves guarantee that quantum corrections to time-dependent observables remain small.
            Contributions from higher topologies can grow with time and eventually compete with the disk contribution, and this is the key idea in the subsequent discussion.
            To determine how these effects change the growth of the black hole interior, we must first specify how its length is defined.

We use the conventions for energy and length of Ref.\,\cite{Stanford:2022fdt} throughout.
            We first consider the disk geometry, whose unique geodesic from $p$ to $q$ has renormalized length $\ell$,
            \begin{align}
                \label{eq:disk-length-state}
                \vcenter{\hbox{\includegraphics{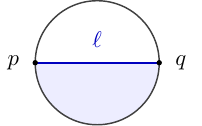}}}.
            \end{align}
            The lower half-disk illustrates the region used to prepare the wavefunction at this slice.
The fixed energy disk wavefunction $u_E(\ell)$ and the disk spectral density are
\begin{equation}
\label{eq:SY-wavefunctions}
  u_E(\ell):=2\sqrt{2}K_{2i\sqrt E}(2e^{-\ell/2}),
  \qquad
  \rho_0(E)=\frac{\sinh(2\pi\sqrt E)}{(2\pi)^2},
\end{equation}
where $K_\nu$ is the modified Bessel function of the second kind \cite{Harlow:2018tqv}.
The wavefunctions obey\footnote{
Here $I_0=\int_{\mathbb R}d\ell\,|\ell\rangle\langle\ell|$ resolves the identity in the Hilbert space obtained in the disk approximation to JT gravity, which retains only disk contributions.
The genus-one gluings below are defined by the conditioned path integral of Sec.~2.3.
}
\begin{align}
  (-\partial_\ell^2+e^{-\ell})u_E(\ell)&=Eu_E(\ell),
  \label{eq:length-Hamiltonian}\\
  \int_{-\infty}^{\infty}d\ell\,u_E(\ell)u_{E'}(\ell)
    &=\frac{\delta(E-E')}{\rho_0(E)},
  \label{eq:length-orthogonality}\\
  \int_0^\infty dE\,\rho_0(E)u_E(\ell)u_E(\ell')
    &=\delta(\ell-\ell').
  \label{eq:length-completeness}
\end{align}
At high energy which we are interested in, we have $\rho_0(E)\rightarrow e^{2\pi\sqrt{E}}/(2(2\pi)^2)$.
By using the energy eigenstates $u_E(\ell)$, the lower half-disk state \eqref{eq:disk-length-state} with an asymptotic boundary arc of length $\beta_-$ is expressed as
\begin{align}\label{eq:HHdecomp}
    \psi_{\beta_-}(\ell) = \int_0^\infty dE \rho_0(E) e^{-\beta_- E}u_E(\ell)\ .
\end{align}
Unlike the usual trumpet with one asymptotic outer boundary, the annulus defining $\mathcal{A}_a(\ell,\ell')$ has an outer boundary composed of two open geodesics of lengths $\ell,\ell'$ and an inner closed geodesic boundary of length $a$ \cite{Stanford:2022fdt}
\begin{align}
\label{eq:elementary-gluing-amplitude}
  \mathcal{A}_a(\ell,\ell')
    &:=\int_0^\infty d\varepsilon\,
      \frac{\cos(a\sqrt\varepsilon)}{2\pi\sqrt\varepsilon}
      u_\varepsilon(\ell)u_\varepsilon(\ell')\notag\\
    &\:=2K_0\!\left(2\sqrt{e^{-\ell}+e^{-\ell'}
             +2e^{-(\ell+\ell')/2}\cosh(a/2)}\right).
\end{align}
The trumpet partition function, with an asymptotic boundary of length $\beta=\beta_+ + \beta_-$ and inner boundary of length $a$, is obtained by gluing eqs.\,\eqref{eq:HHdecomp} and \eqref{eq:elementary-gluing-amplitude}
\begin{align}\label{eq:thermal-trumpet}
\begin{aligned}
  Z_{\rm tr}(\beta,a)
  &=\int d\ell d\ell' \psi_{\beta_+}(\ell)\mathcal{A}_a(\ell, \ell')\psi_{\beta_-}(\ell')\\
  &=\int_0^\infty dE\,
      \frac{\cos(a\sqrt E)}{2\pi\sqrt E}e^{-\beta E}
  =\frac{e^{-a^2/(4\beta)}}{\sqrt{4\pi\beta}}.
\end{aligned}
\end{align}
We use the standard orbifold normalization for the compact torus with one boundary,
\begin{equation}
\label{eq:V11-standard-convention}
  V_{1,1}(b)=\frac{b^2+4\pi^2}{48}.
\end{equation}

\paragraph{Classical linear interior growth.}

In the large-energy, late-time regime of Ref.\,\cite{Stanford:2022fdt}, the boundary wave functions fix the mean of the two boundary-parallel lengths.
After the inverse Laplace transform to fix the microcanonical energy $E$, the integral over $E_1,E_2$ has the late-time WKB form
\begin{align}
 &\int_0^\infty dE_1\,dE_2\,
  \rho_0(E_1)\rho_0(E_2)u_{E_1}(\ell_1)u_{E_2}(\ell_2)
  e^{-it(E_1-E_2)}\delta\!\left(E-\frac{E_1+E_2}{2}\right)\notag\\
 &\hspace{8mm}\approx
  \rho_0(E)
   e^{i\sqrt E(\ell_1-\ell_2)}
   \delta\!\left(\frac{\ell_1+\ell_2}{2}-T\right),
 \qquad T:=2\sqrt E\,t-\log(4E),
 \label{eq:boundary-WKB-factor}
\end{align}
 where we assume microcanonical ensemble with energy $E$.

            On the disk, we have the length-basis inner product $\langle\ell_2|\ell_1\rangle=\delta(\ell_1-\ell_2)$.
            Then the normalized length expectation value is
            \begin{align}
                \begin{aligned}
                    \langle L_{\mathrm{con}}\rangle_0
                    &\approx
                    \frac{\displaystyle\int d\ell_1\,d\ell_2\,\ell_1\,\delta(\ell_1-\ell_2)\rho_0(E)\,e^{i\sqrt{E}(\ell_1-\ell_2)}\delta\Bigl(\frac{\ell_1+\ell_2}{2}-T\Bigr)}
                    {\displaystyle\int d\ell_1\,d\ell_2\,\delta(\ell_1-\ell_2)\rho_0(E)\,e^{i\sqrt{E}(\ell_1-\ell_2)}\delta\Bigl(\frac{\ell_1+\ell_2}{2}-T\Bigr)}=T.
                \end{aligned}
                \label{eq:disk-mean-delta-evaluation}
            \end{align}
This is the usual semiclassical linear growth of the black hole interior, which is consistent with the behavior of the Krylov state complexity and the computational complexity.

\subsection{Penington--Witten gauge}
\begin{figure}[t]
                \centering
                \includegraphics[width=.7\textwidth]{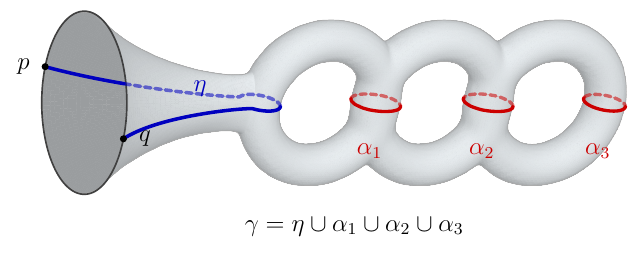}
                \caption{A multi-baby universe emission-reabsorption geometry.
                The separating cut $\gamma$ consists of an open component $\eta$ joining $p,q$ and multiple closed components $\alpha_i$.}
                \label{fig:PW-genus-three-chain}
            \end{figure}

We now move on to take into account the effect of topology change.
Let us first consider the general topology changing geometry as depicted in Fig.\,\ref{fig:PW-genus-three-chain}.
Here, the disk part is the original two-sided black hole, and the handle parts represent the quantum correction.
The two points $p$ and $q$ are on an asymptotic boundary in the disk part.
We consider divisions of the bulk spacetime into two via geodesic timeslice $\gamma$, whose endpoints of open component $\eta$ are $p$ and $q$ and can contain closed geodesic components $\alpha_i$.
In higher genus geometry, such $\gamma$ is non-unique and their number is infinite.
In the following, we always refer to timeslice that divides the spacetime into two disconnected components each of which contains the initial and final timeslice.

In the Penington--Witten (PW) prescription, we compare total length of the timeslice $\gamma$.
If a cut $\gamma$ has one open component $\eta$ and closed components $\alpha_i$, the total length is
\begin{equation}
\label{eq:cut-functional}
  \ell(\gamma)
  =\ell(\eta)+\sum_i \ell(\alpha_i).
\end{equation}
Here we fix the renormalization used for open component ending at the fixed points $p,q$.
Their endpoint counterterms are therefore equal and cancel when two values of $\ell(\gamma)$ are compared.

The PW prescription selects a cut $\widetilde{\gamma}=\widetilde{\eta}\cup\big(\bigcup_i\widetilde{\alpha}_i\big)$ of minimum total length
\begin{equation}
\label{eq:PW-global-minimality}
  \ell(\gamma)\geq\ell(\widetilde{\gamma})
  \qquad\text{for all }\gamma.
\end{equation}
Once a timeslice $\widetilde{\gamma}$ is selected, the interior length observable is only its open component $\widetilde{\eta}$,
\begin{equation}
\label{eq:open-length-functional}
  L_{\rm con}(M;p,q):=\ell\bigl(\widetilde{\eta}\bigr).
\end{equation}
Although the closed components $\alpha_i$'s take part in selecting $\widetilde{\gamma}$ and affect the value of the length, they do not contribute to the length $L_{\rm con}(M;p,q)$.
We note that PW timeslice may not be unique for identical $(p,q)$, and the definition of $L_{\rm con}(M;p,q)$ can be ambiguous.
We will see that the set of such degenerate configurations is measure zero and can be neglected in the calculation of the expectation value of $L_{\mathrm{con}}(M;p,q)$.

Time evolution of universe with boundary endpoints fixed is a phase space gauge symmetry generated by Hamiltonian.
The same should hold for the time evolution with possible topology change.
We refer to this choice of timeslice as the Penington--Witten gauge. We note that
sewing the conditioned wavefunctions reproduces $Z(\beta_1+\beta_2)$ through genus one (subsection \ref{subsec:resolution}), providing a necessary consistency check for a physical resolution of the identity.

\subsection{Wavefunctions and conditioned GPI}

            For a fixed separating slice $\gamma$, we denote the regions below and above this cut in Fig.\,\ref{fig:PW-genus-three-chain} by $\mathcal{M}_-$ and $\mathcal{M}_+$, respectively.
            The boundary of $\mathcal{M}_-$ consists of the cut $\gamma$, including its closed components, and the lower asymptotic boundary arc from $p$ to $q$.
            We denote the renormalized lengths of the lower and upper asymptotic boundary arcs by $\beta_-$ and $\beta_+$, respectively, so that $\beta_-+\beta_+=\beta$.
            If $\gamma$ minimizes the total renormalized length in both $\mathcal{M}_-$ and $\mathcal{M}_+$, it remains minimal after the two regions are glued \cite{Penington:2023dql}.
            This property allows us to impose minimality separately in $\mathcal{M}_-$ and $\mathcal{M}_+$ when constructing wavefunctions by a gravitational path integral with condition.
            For the lower wavefunction, we fix the cut boundary to be $\gamma_{\rm i}$ and integrate over regions $\mathcal{M}_-$ in which every other admissible cut has greater total renormalized length than $\gamma_{\rm i}$.
            We call such GPI with condition as \emph{conditioned GPI}.
            With asymptotic boundary length $\beta_-$, the \emph{conditioned wavefunction} is
            \begin{equation}\label{def_of_consditioned_wf}
                \Psi[\gamma_{\rm i},\beta_-]=\int_{\forall\gamma\subset \mathcal{M}_- :\ell(\gamma)>\ell(\gamma_{\rm i})} [Dg]_{\beta_-}^{\gamma_{\rm i}} ~e^{-S[g]}.
            \end{equation}
            The upper wavefunction $\Psi[\beta_+,\gamma_{\rm f}]$ is defined analogously in $\mathcal{M}_+$ with cut boundary $\gamma_{\rm f}$ and the asymptotic boundary $\beta_+$.

In general, the spacetime $\mathcal{M}$ can have multiple PW timeslices. However, in the GPI with asymptotic boundary conditions fixed, such spacetimes are \emph{measure zero}, which allows us to ignore them in the evaluation of the partition function.\footnote{Note that when we set PW timeslices as initial and final conditions, such spacetimes with multi-PW timeslices have non-zero measure, and the amplitude is finite.}
Thus, we can glue the bra and ket conditioned wavefunctions using the usual path-integral measure.
Now, recall that the timeslice $\gamma=(\ell;a_1,\ldots,a_m)$ contains an open component $\ell$ and any number of closed components $a_i$'s. An open component has one length integral $d\ell$, represented with initial and final length by $\delta(\ell_{\rm f}-\ell_{\rm i})$. A closed component has length and twist measure $a\,da$, giving $\delta(a-a')/a$.
Thus for a timeslice $\gamma=(\ell;a_1,\ldots,a_m)$, the measure is
\begin{align}
    \int d\mu(\gamma)
 =\sum_{m=0}^{\infty}\frac1{m!}
   \int_{-\infty}^{\infty}d\ell\prod_{j=1}^{m}
   \left(\int_0^\infty a_j\,da_j\right).
\end{align}
The factor $1/m!$ accounts for permutations of the $m$ circles of lengths $a_1,\ldots,a_m$ along which we glue $\mathcal{M}_-$ to $\mathcal{M}_+$.
We omit closed surfaces disconnected from both $\mathcal{M}_-$ and $\mathcal{M}_+$, since their contribution cancels when we divide each path integral by the partition function with no boundaries.

For real $\beta_\pm>0$, the two orientations are related by Euclidean reflection, so
$\Psi[\beta_+,\gamma]=\Psi[\gamma,\beta_+]^*$.
Each conditioned wavefunction already includes the path-integral over geometries on
its side of the cut.
We therefore integrate only over the common cut, with measure $d\mu(\gamma)$,
\begin{equation}\label{eq:conditioned-gpi}
 Z(\beta_++\beta_-)
 =\int d\mu(\gamma)\,\Psi[\gamma,\beta_+]^*\Psi[\gamma,\beta_-].
\end{equation}

Let $|\mathrm{TFD}(\beta)\rangle$ denote the unnormalized thermofield double at
inverse temperature $\beta$, prepared by an asymptotic boundary arc of length
$\beta/2$. The left-hand side of \eqref{eq:conditioned-gpi} is then the boundary
inner product
$\langle\mathrm{TFD}(2\beta_+)|\mathrm{TFD}(2\beta_-)\rangle$.
The PW boundary-to-bulk map
assigns to each such state conditioned PW wavefunction,
\begin{equation}
    {}_{\rm bulk}\langle\gamma|W|\mathrm{TFD}(\beta)\rangle_{\rm bdry}=\Psi[\gamma,\beta/2].
\end{equation}
The full sewing identity equates the boundary and bulk inner products for every
pair of these thermal states, so $W$ is an isometry. We will explicitly verify this up for genus one topology in subsection~\ref{subsec:resolution}.

The pullback $\tilde{L}$ of the bulk operator $L$ reproduces its matrix elements between
states in the image of $V$,
\begin{equation}
 \widetilde L=W^\dagger L W,\qquad
 \langle\phi|\widetilde L|\psi\rangle_{\rm bdry}
 =\langle W\phi|L|W\psi\rangle_{\rm bulk},
\end{equation}
whenever $W|\psi\rangle_{\rm bdry}$ lies in the domain of $L$. For the PW interior length, $L$ acts
by multiplication by the open length $\ell$ of the cut. Its thermal matrix
elements are thus obtained by inserting $\ell$ in \eqref{eq:conditioned-gpi}.

\section{Connected geodesic observable in Penington--Witten gauge}
\label{sec:connected-geodesic-observable}

In this section, we classify the possible timeslices in the genus-one case and identify the conditions for the timeslice to be a Penington--Witten timeslice.

\subsection{Classification of timeslices}
            We are interested in the leading quantum correction, namely genus one topology, and the decomposition of the full GPI $Z(\beta)$.
            In the disk geometry case, the geodesic timeslice is unique, and there is no ambiguity in timeslice nor in the interior.

\begin{figure}[t]
                    \includegraphics[width=15cm]{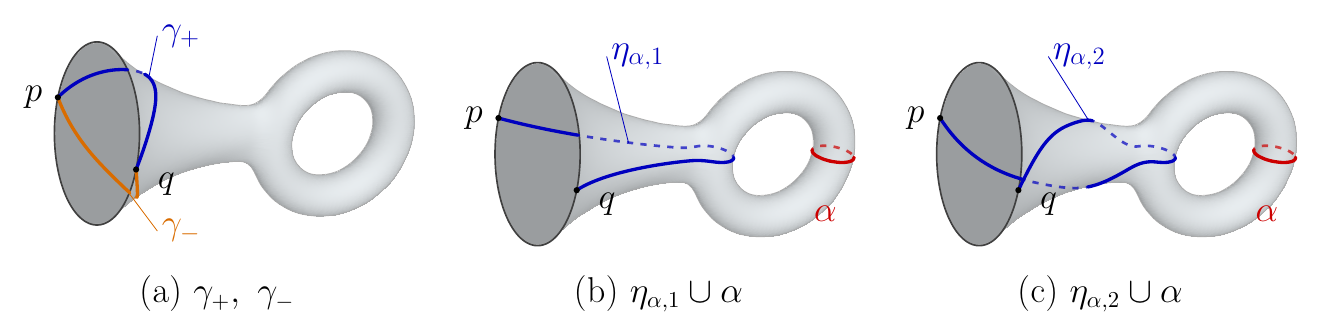}
                \caption{Candidate separating cuts on a genus-one surface.
                In (a), each boundary-parallel curve separates the surface into two.
                In (b,c), the blue open curve $\eta_{\alpha,j}$ and the red closed curve $\alpha$ together separate the surface.
                The two panels show the two choices of open curve for the same $\alpha$ and endpoints $p,q$.}
                \label{fig:PW-genus-one-cuts}
            \end{figure}

            Next, let us consider genus one geometry.
            For a simple closed geodesic $\alpha$ that is not parallel to the asymptotic boundary, the open arc from $p$ to $q$ can pass through the handle in either direction.
            We denote a shortest geodesic in each direction by $\eta_{\alpha,j}$, with $j=1$ for Fig.\,\ref{fig:PW-genus-one-cuts}(b) and $j=2$ for (c).
            Each arc together with $\alpha$ divides the surface into two.
            We also have two open geodesics $\gamma_\pm$ which are parallel to the upper and lower asymptotic boundary arcs, respectively.
            Figure~\ref{fig:PW-genus-one-cuts} shows the connected cuts $\gamma_\pm$ in (a) and the disconnected cuts $\eta_{\alpha,j}\cup\,\alpha$ in (b,c).
            To find the cut of minimum total length, it suffices to consider these three cases.\footnote{When a slice is connected, it consists of a single geodesic from $p$ to $q$ that separates the surface into two pieces.
            With $p$ and $q$ fixed, any such slice can be continuously deformed into either $\gamma_+$ or $\gamma_-$ in (a).
            When a slice is disconnected, a closed component parallel to both the asymptotic and geodesic boundaries is prohibited because it would leave the entire asymptotic boundary in solely one of the two pieces.
            Any other simple closed geodesic $\alpha$ cuts the torus into a pair of pants whose only simple closed geodesics are its three boundaries, so no second closed component is needed.
            If the open component $\eta_{\alpha,j}$ alone separates the torus, the disconnected slice $\eta_{\alpha,j}\cup\alpha$ cannot be shortest because it is longer by $\ell(\alpha)$.
            This happens if both copies of $\alpha$ lie on the same side of $\eta_{\alpha,j}$ on the pair of pants.
            A disconnected slice can therefore be shortest only if one copy of $\alpha$ lies on each side of $\eta_{\alpha,j}$.
            For each $\alpha$, cases (b) and (c) distinguish which copy lies to the left of the arc directed from $p$ to $q$.
            Within each case the arc can wind around $B_b$, and Appendix~\ref{subsec:connected-disconnected-cuts} determines the shortest winding.}
            We will perform such determination in detail in the next section.

\paragraph{Open geodesic $\eta_{\alpha,j}$ and one closed geodesic $\alpha$.}
For either $j=1$ or $j=2$, we compare the total length of $\eta_{\alpha,j}\cup\,\alpha$ with the lengths of the two connected cuts.
The necessary and sufficient condition is
\begin{equation}\label{eq:condition-open-closed}
\ell(\eta_{\alpha,j}\cup\alpha)=\ell(\eta_{\alpha,j})+\ell(\alpha)<\min\big\{\ell(\gamma_+),\ell(\gamma_-)\big\}.
\end{equation}
When this condition holds, $\eta_{\alpha,j}\cup\,\alpha$ is shortest in both $\mathcal{M}_+$ and $\mathcal{M}_-$.
As stated earlier, this implies it is also shortest in $\mathcal{M}=\mathcal{M}_+\cup\mathcal{M}_-$.

\paragraph{Open geodesic $\gamma_{\pm}$.}
This case requires detailed analysis, as we must compare the total length with $\gamma_-$ and infinitely many $\eta_{\alpha,j}\cup\,\alpha$.
Thus the necessary and sufficient condition is
\begin{equation}\label{eq:condition-openonly}
\ell(\gamma_+)<\ell(\gamma_-)\qquad\text{and}\qquad\ell(\gamma_+)<\min_{\alpha,\,j\in\{1,2\}}\ell(\eta_{\alpha,j}\cup\alpha).
\end{equation}
The main technical task is to determine which geometries satisfy eq.\,\eqref{eq:condition-openonly} and therefore enter the conditioned path integral eq.\,\eqref{eq:conditioned-gpi}.

\subsection{Correction to wavefunction and open geodesic length}

We compute the genus-one correction to the  open length at fixed energy $E$ and time $t$ by summing over connected and disconnected cuts.
For real $\beta>0$ we prepare the boundary wavefunctions at complex times $\beta/2\pm it$, performing their energy integrals before the gluing integrals.
The inverse Laplace transform in $\beta$ then fixes the microcanonical energy $E$.
At fixed $E,t$, the genus-$g$ path integral has measure $d\mu_g$, with the topological weight $e^{(1-2g)S_0}$ factored out as in eq.\,\eqref{eq:JT-genus-expansion}.
The unnormalized length moment and the partition function at each genus are
\begin{align}
    N_g(E,t)&:=\int L_{\mathrm{con}}\,d\mu_g,\qquad
    Z_g(E):=\int d\mu_g,\qquad g=0,1,
\end{align}
where $L_{\mathrm{con}}$ is defined in eq.\,\eqref{eq:open-length-functional}.
The normalized expectation value up to genus one is
\begin{align}
    \begin{aligned}
        \frac{N_0+e^{-2S_0}N_1}{Z_0+e^{-2S_0}Z_1}
    &=\underbrace{\frac{N_0}{Z_0}}_{\langle L_{\mathrm{con}}\rangle_0}
      +e^{-2S_0}\frac{N_1-\langle L_{\mathrm{con}}\rangle_0 Z_1}{Z_0}
      +O(e^{-4S_0}) \\
    &=\langle L_{\mathrm{con}}\rangle_0+\frac{e^{-2S_0}}{Z_0}\int \bigl(L_{\mathrm{con}}-\langle L_{\mathrm{con}}\rangle_0\bigr)\,d\mu_1+O(e^{-4S_0}).
    \end{aligned}
\end{align}
The second term is the leading quantum correction to be calculated for both disconnected and connected case in the following.

\begin{figure}[t]
                \centering
                \resizebox{.98\textwidth}{!}{\includegraphics{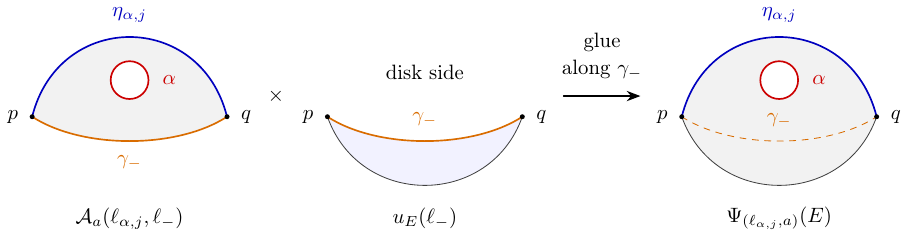}}
                \caption{Gluing construction of the wavefunction in eq.\,\eqref{eq:half-disconnected-amplitude} for the lower region $\mathcal M_-$.
                The trumpet and disk are glued along $\gamma_-$ (orange), leaving the cut $\eta_{\alpha,j}\cup\,\alpha$ (blue and red) for either $j=1$ or $j=2$ in Fig.\,\ref{fig:PW-genus-one-cuts}(b,c).
                In the integral, $\ell=\ell_{\alpha,j}$ is the length of $\eta_{\alpha,j}$, $a=\ell(\alpha)$, and $\ell'=\ell_-$ ranges over $\ell_->\ell_{\alpha,j}+a$.}
                \label{fig:disconnected-wavefunction-gluing}
            \end{figure}

\paragraph{Open geodesic $\eta_{\alpha,j}$ and one closed geodesic $\alpha$.}
For each cut in Fig.\,\ref{fig:PW-genus-one-cuts}(b,c), the open and closed components are $\eta_{\alpha,j}$ and $\alpha$, respectively.
The gluing construction is shown in Fig.\,\ref{fig:disconnected-wavefunction-gluing}.
On either side of bra and ket, the competing connected geodesic has length $\ell_+$ or $\ell_-$.
The condition \eqref{eq:condition-open-closed} restricts $\ell_{\pm}$ to $\ell_{\pm}>\ell_{\alpha,j}+a$, with $\ell_{\alpha,j}:=\ell(\eta_{\alpha,j})$, $a:=\ell(\alpha)$.
At energy $E>0$, the wavefunction for one side is
\begin{equation}
 \label{eq:half-disconnected-amplitude}
 \Psi_{(\ell_{\alpha,j},a)}(E)
 =\int_{\ell_{\alpha,j}+a}^{\infty}d\ell_{\pm}\,
   \mathcal{A}_a(\ell_{\alpha,j},\ell_{\pm})\,u_E(\ell_{\pm}).
\end{equation}
This is the path integral over the region on the right of Fig.\,\ref{fig:disconnected-wavefunction-gluing}, with open and closed geodesic boundaries of lengths $\ell_{\alpha,j}$ and $a$ and an asymptotic boundary arc.\footnote{
This contraction follows the conditioned path-integral gluing of Sec.~2.3.
Under the PW restriction, $\int_{\ell_{\alpha,j}+a}^{\infty}d\ell_\pm\,|\ell_\pm\rangle\langle\ell_\pm|\neq I_0$, so the restricted integral is not even a disk resolution of the identity.
The same remark applies to eq.\,\eqref{eq:half-handle-amplitude}.
}
The two sides are glued with the measure $d\ell\,a\,da$, where the factor $a$ comes from integration over the twist along the closed geodesic.
For a disconnected cut, $L_{\mathrm{con}}=\ell$, and its contribution to the normalized expectation value is
\begin{equation}
 \begin{aligned}
 \delta\langle L_{\mathrm{con}}\rangle_{1,{\rm disconnected}}
 :={}&\frac{e^{-2S_0}}{Z_0}\int \bigl(\ell-\langle L_{\mathrm{con}}\rangle_0\bigr)\,d\mu_1\\[0.12em]
 \:={}&\frac{e^{-2S_0}}{\rho_0(E)}
    \int_{-\infty}^{\infty}d\ell\int_0^\infty a\,da\,
      \bigl(\ell-\langle L_{\mathrm{con}}\rangle_0\bigr)\\[0.2em]
 &\qquad\times\int_0^\infty dE_1\,dE_2\,\rho_0(E_1)\rho_0(E_2)
      \delta\!\left(E-\frac{E_1+E_2}{2}\right)\\[0.35em]
 &\qquad\qquad\times e^{-it(E_1-E_2)}
      \Psi_{(\ell,a)}(E_1)\Psi_{(\ell,a)}(E_2)^* .
 \end{aligned}
 \label{eq:disconnected-microcanonical-mean}
\end{equation}

\paragraph{Open geodesic $\gamma_+$.}
For the PW cut to be $\gamma_+$, its length $\ell_+$ must be no greater than the length $\ell_-$ of the other boundary-parallel geodesic $\gamma_-$ joining $p$ and $q$.
We must also compare $\gamma_+$ with the disconnected cuts through the torus.
The trumpet meets the torus along the closed geodesic $B_b$ of length $b$.

On each torus with boundary length $b$, we can translate the two projected endpoints together around $B_b$ holding $\ell_-,\ell_+$ fixed, using the twist $0\leq\tau\leq b$ degree of freedom at $B_b$.
A position is allowed if $\ell_+\leq\ell_{\alpha,j}+a_\alpha$ for every simple closed geodesic $\alpha$ and each $j\in\{1,2\}$, where $\ell_{\alpha,j}:=\ell(\eta_{\alpha,j})$.
The integral of $d\vartheta$ over allowed values of the common arclength coordinate $\vartheta$ measures the portion of $B_b$ on which $\gamma_+$ is minimal among all timeslices.
The volume $b\,\overline V_{\rm PW}(b,\ell_-,\ell_+)$ is the integral of this restricted Weil-Petersson volume over $\mathcal M_{1,1}(b)$.

We glue the restricted torus to the trumpet with measure $b\,db$ and contract the other open geodesic with the disk wavefunction $u_E(\ell_-)$.
The contribution of the handle cap to the wavefunction at fixed $E$ and $\ell_+$ is
\begin{equation}
 \label{eq:half-handle-amplitude}
 \Psi_{\ell_+}(E)=\int_0^\infty b\,db\int_{\ell_+}^\infty d\ell_-\,
    \mathcal{A}_b(\ell_+,\ell_-)\,u_E(\ell_-)\,
    \overline V_{\rm PW}(b,\ell_-,\ell_+).
\end{equation}
Here $\mathcal{A}_b$ is the trumpet amplitude in eq.\,\eqref{eq:elementary-gluing-amplitude}.
Note that the $bdb$ measure is still there because we expressed the restricted Weil-Petersson volume as $b\,\overline V_{\rm PW}(b,\ell_-,\ell_+)$.
For the connected cut $\gamma_+$, $L_{\mathrm{con}}=\ell_+$, and its contribution to the normalized average is
\begin{equation}
 \begin{aligned}
 \delta\langle L_{\mathrm{con}}\rangle_{1,{\rm connected}}
 :={}&\frac{e^{-2S_0}}{Z_0}\int \bigl(\ell-\langle L_{\mathrm{con}}\rangle_0\bigr)\,d\mu_1\\[0.12em]
 \:={}&\frac{e^{-2S_0}}{\rho_0(E)}
    \int_{-\infty}^{\infty}d\ell_+\,
      \bigl(\ell_+-\langle L_{\mathrm{con}}\rangle_0\bigr)\\[0.1em]
 &\quad\times\int_0^\infty dE_1\,dE_2\,\rho_0(E_1)\rho_0(E_2)
      \delta\!\left(E-\frac{E_1+E_2}{2}\right)\\[0.3em]
 &\qquad\quad\times e^{-it(E_1-E_2)}
      \Psi_{\ell_+}(E_1)u_{E_2}(\ell_+)^* +(\text{complex conjugate}).
 \end{aligned}
 \label{eq:connected-microcanonical-mean}
\end{equation}
In Section~\ref{sec:one-boundary}, we will evaluate the restricted WP volume, and will determine the length expectation value.

\section{The genus-one restricted Weil--Petersson volume}
\label{sec:one-boundary}

In this section, we will determine the restricted Weil-Petersson volume $b~\overline V_{\rm PW}$, and use it to evaluate the late time expectation value of the interior volume.

\subsection{The restricted Weil--Petersson volume}

The genus-one surface consists of a trumpet glued along its geodesic boundary $B_b$, of length $b$, to a torus with one boundary.
For fixed asymptotic endpoints $p,q$, the PW prescription selects the cut of minimal total length.

\begin{figure}[t]
 \centering
 \includegraphics{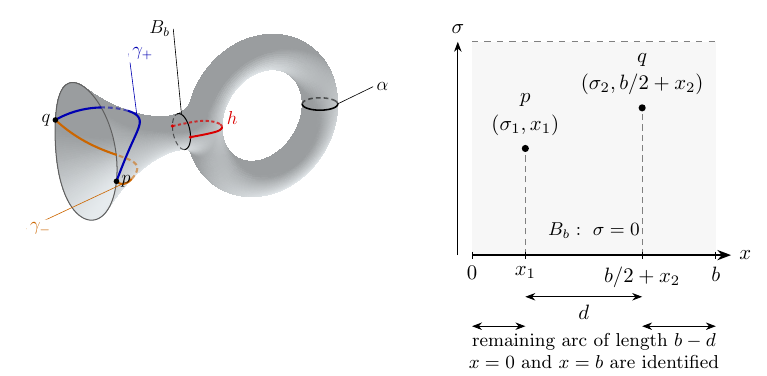}
 \caption{The boundary-parallel geodesics $\gamma_+$ (blue, length $\ell_+$) and $\gamma_-$ (orange, length $\ell_-$) join $p$ to $q$ around opposite sides of the trumpet.
 The red line of length $h$ is a geodesic connecting two points $x=0$ and $x=b/2$ on the geodesic boundary $B_b$.
 The right graph shows one period of the arclength coordinate.
 The projected endpoints $x=x_1$ and $x=b/2+x_2$ divide $B_b$ into arcs of lengths $d$ and $b-d$.}
 \label{fig:PW-trumpet-setup}
\end{figure}

In units of the curvature radius, the trumpet metric is
\begin{equation}
 ds^2=d\sigma^2+\cosh^2\!\sigma\,dx^2,\qquad
 \sigma\geq0,\qquad x\sim x+b.
\end{equation}
Here $\sigma$ is proper distance from $B_b$ and $x$ is arclength on $B_b$, extended radially through the trumpet.
At the asymptotic cutoff, let us take $p=(\sigma_1,x_1)$ and $q=(\sigma_2,b/2+x_2)$, so $x_1$, $x_2$ are displacements measured along $B_b$ from $x=0$ and $x=b/2$, respectively (Fig.~\ref{fig:PW-trumpet-setup}, right).
The two arcs $I_{pq},I_{qp}$ of the asymptotic boundary run between the endpoints in opposite directions.
We choose the orientation so that their projections onto $B_b$ have lengths
\begin{equation}
 I_{pq}:\quad d=\frac b2+x_2-x_1,\qquad
 I_{qp}:\quad b-d,\qquad 0<d\leq\frac b2 .
 \label{eq:complementary-boundary-arcs}
\end{equation}
We also introduce the parameters
\begin{equation}
 \vartheta=\frac{x_1+x_2}{2}\pmod b,\qquad
 x_-=\frac{x_1-x_2}{2}=\frac{b-2d}{4}.
 \label{eq:global-vartheta-main}
\end{equation}
By changing $\vartheta$ at fixed $d$, both endpoints $p$, $q$ are translated  by the same arclength.
This translation is the twist degree of freedom at $B_b$ in the full moduli space.

Now, by taking the cutoff $\epsilon\to0$ with each $\sigma_i+\log\epsilon$ fixed, the finite radial contribution is $\widehat\sigma_+=\sigma_1+\sigma_2+2\log\epsilon$.
The renormalized lengths $\ell_\pm:=\ell(\gamma_\pm)$ of the two geodesics in Fig.\,\ref{fig:PW-trumpet-setup} are
\begin{equation}
 \ell_+=\widehat\sigma_++2\log\sinh\frac d2,\qquad
 \ell_-=\widehat\sigma_++2\log\sinh\frac{b-d}{2}.
 \label{eq:ell-ellprime-exact}
\end{equation}
See Appendix \ref{subsec:connected-disconnected-cuts} for detailed derivation.
From these formulas, $\ell_+\leq\ell_-$ is equivalent to $d\leq b/2$.
For later use, we introduce the quantity
\begin{equation}
 y:=\frac{\ell_--\ell_+}{2}
   =\log\frac{\sinh((b-d)/2)}{\sinh(d/2)}\quad\Big(\Longleftrightarrow\tanh\frac d2=\frac{\sinh(b/2)}{\cosh(b/2)+e^y}\Big),
 \label{eq:d-exact}
\end{equation}
which determines $d$ at fixed $b$ independently of the cutoff $\epsilon$.

Now, we proceed to compare $\ell_+$ with the total length of each disconnected cut $\eta_{\alpha,j}\cup\alpha~(j=1,2)$ in Fig.\,\ref{fig:PW-genus-one-cuts}(b,c).
When we cut the compact torus along the simple closed geodesic $\alpha$ of length $a:=\ell(\alpha)$, the resulting pair of pants has boundary lengths $(b,a,a)$.
At this moment, observe that there is a geodesic of length $h$ that connects $x=0$ and $x=b/2$ on the geodesic boundary $B_b$, which intersects with $B_b$ perpendicularly at these points (see Fig.\,\ref{fig:PW-trumpet-setup} left).
The length $h$ is determined by the pentagon identity  $\sinh(h/2)=\cosh(a/2)/\sinh(b/4)$.
For $j=1,2$, let $\theta_j\equiv\vartheta-c_{\alpha,j}$ in $(-b/2,b/2]$.
Then, the open lengths $\ell_{\alpha,j}:=\ell(\eta_{\alpha,j})$ of the two arcs are given by
\begin{equation}
 \ell_{\alpha,j}=\widehat\sigma_+
   +2\log\!\left(\sinh\frac h2\cosh x_-
                   +\cosh\frac h2\cosh\theta_j\right),~(j=1,2).
 \label{eq:pants-distance-compact}
\end{equation}
Again, see Appendix \ref{subsec:connected-disconnected-cuts} for further details.

For either value of $j$, the disconnected cut $\eta_{\alpha,j}\cup\,\alpha$ violates the minimality of the connected cut when $\ell_{\alpha,j}+a<\ell_+$.
This is equivalent to $\cosh\theta_j<R(a;b,d)$, where
\begin{equation}
 R(a;b,d)=
 \frac{e^{-a/2}\sinh(d/2)-\sinh(h/2)\cosh x_-}{\cosh(h/2)} .
 \label{eq:R-finite-b}
\end{equation}
The allowed positions form an interval $I_{\alpha,j}$ of half-width
\begin{equation}
 \Theta_{\rm PW}(a;b,d)=
 \begin{cases}
    \arccosh R(a;b,d), & R(a;b,d)>1,\\
    0, & R(a;b,d)\leq1 .
 \end{cases}
 \label{eq:ThetaR-main}
\end{equation}
Appendix~\ref{subsec:gap-intervals} shows that each interval $I_{\alpha,j}$ lies within the corresponding gap interval $G_{\alpha,j}$ defined by the set of points on $B_b$ from which perpendicular geodesic intersects with $B_b$ again without self-intersection, centered at $c_{\alpha,j}$.
Since the gap intervals are pairwise disjoint \cite{Mirzakhani:2007simple}, the intervals $I_{\alpha,j}$ are also disjoint.

To calculate the volume on which the shorter connected cut is minimal, we average over $\vartheta$ and integrate over moduli,
\begin{align}
 \overline V_{\rm PW}(b,d)
 &=\frac1b\int_0^b d\vartheta\int_{\mathcal M_{1,1}(b)}
        dV_{\rm WP}\,\mathbf1_{\{\gamma_+\ {\rm is\ minimal}\}}\notag\\
 &=V_{1,1}(b)
       -\frac{2}{b}\int_0^\infty da\,a\,\Theta_{\rm PW}(a;b,d).
 \label{eq:Vgood-exact-main}
\end{align}
Each curve excludes two intervals of width $2\Theta_{\rm PW}$.
In the standard orbifold convention of eq.\,\eqref{eq:V11-standard-convention}, the measure after unfolding the sum over unoriented curves is $a\,da/2$, so the coefficient of the integral is $2/b$.
The alternative evaluation of this volume using ribbon diagram with thin limit is also presented in appendix \ref{sec:graph-counting-genus-one}.

\subsection{The bulk resolution of identity at genus one}\label{subsec:resolution}

We test the sewing identity \eqref{eq:conditioned-gpi} between two thermal boundary states by integrating their conditioned wavefunctions over the common cut, showing that the boundary to bulk map is indeed isometric. Let $\beta_1,\beta_2>0$ be the lengths of the two boundary arcs and set $\beta=\beta_1+\beta_2$. In genus one geometry, the cut is either a single open geodesic of length $\ell$ or an open geodesic accompanied by one closed geodesic of length $a$. Restoring the topological weights in \eqref{eq:half-handle-amplitude} and \eqref{eq:half-disconnected-amplitude}, the wavefunctions are given by
\begin{align}
 \Psi[\ell,\beta_j]
 &=e^{S_0/2}\int_0^\infty dE\,\rho_0(E)e^{-\beta_jE}
   \bigl(u_E(\ell)+e^{-2S_0}\Psi_\ell(E)\bigr),\\
 \Psi[(\ell,a),\beta_j]
 &=e^{-S_0/2}\int_0^\infty dE\,\rho_0(E)e^{-\beta_jE}
   \Psi_{(\ell,a)}(E).
\end{align}
We will evaluate the overlaps of these wavefunctions and show that they reproduce the thermal partition function at each genus.

At leading order, the two disk contributions in $\Psi[\ell,\beta_j]$ have overlap $e^{S_0}Z_0(\beta)$ by the orthogonality relation \eqref{eq:length-orthogonality}.
At the next leading order $e^{-S_0}$, we sew across a connected cut pairs the disk on one side with the handle contribution $\Psi_\ell(E)$ on the other, or across a disconnected cut pairing the two wavefunctions $\Psi_{(\ell,a)}(E)$. Let us then consider the two boundary-parallel geodesics of length $\ell_1,\ell_2$. It therefore suffices to show that the sum of the two cut contributions at fixed $\ell_1,\ell_2$ equals the unrestricted torus amplitude,
\begin{align}
 &\int_0^\infty b\,db\,\overline V_{\rm PW}(b,d)\,
             \mathcal{A}_b(\ell_1,\ell_2)+\int_0^\infty a\,da\int_{-\infty}^{\min(\ell_1,\ell_2)-a}\!dL\,
             \mathcal{A}_a(L,\ell_1)\mathcal{A}_a(L,\ell_2)\\
 &\qquad=\int_0^\infty b\,db\,V_{1,1}(b)\,\mathcal{A}_b(\ell_1,\ell_2).
\end{align}
Here \eqref{eq:d-exact} determines the endpoint separation $d$ for each $b$ from $y=|\ell_2-\ell_1|/2$.

To see the above, notice that in the disk--handle term the common cut is the shorter of these two geodesics. In a disconnected cut the common open length $L$ must satisfy $L+a<\min(\ell_1,\ell_2)$.
After the $L$ integration in the fixed-length trumpet identity \eqref{eq:conditional-trumpet-product}, the allowed interval for the common endpoint displacement $\theta$ on the boundary of length $b$ has width $2\Theta_{\rm PW}(a;b,d)$.
\begin{equation}
 \int_{-\infty}^{\min(\ell_1,\ell_2)-a}\!dL\,
       \mathcal{A}_a(L,\ell_1)\mathcal{A}_a(L,\ell_2)
 =\int_0^\infty db\,\mathcal{A}_b(\ell_1,\ell_2)\,
       2\Theta_{\rm PW}(a;b,d).
\end{equation}
The measure $a\,da$ comes from integrating the twist along the closed component of the cut, whose period is $a$. The disconnected contribution therefore restores exactly the intervals excluded from the connected one. By \eqref{eq:Vgood-exact-main} the sum of the two weights is
\begin{equation}
 b\overline V_{\rm PW}(b,d)
 +2\int_0^\infty a\,da\,\Theta_{\rm PW}(a;b,d)=bV_{1,1}(b).
\end{equation}
The dependence on the endpoint separation has canceled at each $b$.

The unrestricted torus volume now multiplies a single trumpet amplitude between the two disk wavefunctions. In the spectral representation \eqref{eq:elementary-gluing-amplitude}, integration over $\ell_1,\ell_2$ identifies both boundary energies with the trumpet energy by \eqref{eq:length-orthogonality}. The two disk spectral densities cancel, leaving the thermal trumpet amplitude $Z_{\rm tr}(\beta,b)$ in \eqref{eq:thermal-trumpet}.
The weight per unit $b$ is $bV_{1,1}(b)Z_{\rm tr}(\beta,b)$, with the full torus volume \eqref{eq:V11-standard-convention}.
The genus-one JT partition function is the integral of this weight over $b$~\cite{Saad:2019lba},
\begin{equation}
 \begin{aligned}
 bV_{1,1}(b)Z_{\rm tr}(\beta,b)
 &=\frac{b(b^2+4\pi^2)}{48\sqrt{4\pi\beta}}\,e^{-b^2/(4\beta)},\\
 Z_1(\beta)
 &=\int_0^\infty b\,db\,V_{1,1}(b)Z_{\rm tr}(\beta,b)
 =\frac{\sqrt\beta(\beta+\pi^2)}{12\sqrt\pi}.
 \end{aligned}
 \label{eq:bulk-cap-sewing-check-finite-b}
\end{equation}
Through genus one, the overlap includes both the disk term and the torus term with its weight $e^{-S_0}$,
\begin{align}
 &\int d\ell\,\Psi[\ell,\beta_1]^*\Psi[\ell,\beta_2]
 +\int d\ell\int_0^\infty a\,da\,
       \Psi[(\ell,a),\beta_1]^*\Psi[(\ell,a),\beta_2]\notag\\
 &\qquad=\frac{e^{S_0+\pi^2/\beta}}{4\sqrt\pi\,\beta^{3/2}}
 +e^{-S_0}\frac{\sqrt\beta(\beta+\pi^2)}{12\sqrt\pi}
 +O(e^{-3S_0}).
 \label{eq:bulk-cap-sewing-check}
\end{align}
The genus expansion here is taken at fixed $\beta$. For every positive splitting $\beta=\beta_1+\beta_2$, the result reproduces the JT inner product through genus one for the thermal states of Sec.~2.3 and, by linearity, for states in their span.

\subsection{The length of the open geodesic}
\label{subsec:direct-late-time-calculation}

We evaluate the connected and disconnected contributions in eqs.\,\eqref{eq:connected-microcanonical-mean} and \eqref{eq:disconnected-microcanonical-mean} using the boundary WKB approximation \eqref{eq:boundary-WKB-factor}. The exact calculation is provided in appendix \ref{app:finite-b-moments}.

At fixed $T$, let us rewrite the ordered boundary lengths as $T-y$ and $T+y$, with $y\geq0$ and $k=2\sqrt E$.
The Jacobian is $d\ell\,d\ell'=2\,dT\,dy$.
For the connected cut, the ordered amplitude already comes with its complex conjugate in eq.\,\eqref{eq:connected-microcanonical-mean}.
For the disconnected cut, the two orderings of the independent boundary lengths give conjugate phases.
In either case their sum is $2\cos(ky)$.
The disk density cancels the denominator, giving
\begin{equation}
 \delta\langle L_{\mathrm{con}}\rangle_1^{\mathrm{WKB}}
 =4e^{-2S_0}\int_0^\infty dy\,\cos(ky)
       \big(F_{\mathrm c}(y)+F_{\mathrm d}(y)\big),
 \label{eq:exact-direct-mean-integral}
\end{equation}
where $F_{\mathrm c}$ and $F_{\mathrm d}$ come from connected and disconnected cuts.

\paragraph{Connected slice.}
The measured length is $\ell=\ell_+=T-y$, while the other boundary-parallel geodesic has length $\ell'=\ell_-=T+y$.
The insertion after subtracting disk contribution is $\ell-T=-y$, so the connected contribution is
\begin{equation} \label{eq:graph-function-integral}
 F_{\mathrm c}(y)=-y\int_0^\infty b\,db\,
  \mathcal{A}_b(T-y,T+y)\,
  \overline V_{\mathrm{PW}}(b,d),
\end{equation}
where eq.\,\eqref{eq:d-exact} determines $d$ at fixed $b,y$.
The late-time limit is $T\to\infty$ at fixed $E$, with $b$ integrated over all boundary lengths.
As we show below, when $y/T$ is held fixed between zero and one, the leading contribution comes from boundary lengths $b$ proportional to $T$.
We therefore evaluate $\overline V_{\mathrm{PW}}(b,d)$ in the large-$b$ limit.
In the graph approximation $b\to\infty$, $d=\max\{b/2-y,0\}+O(1)$ by eq.\,\eqref{eq:d-exact}.
For $b\gg1$ and $y-b/2\gg1$, the denominator in eq.\,\eqref{eq:d-exact} is dominated by $e^y$, so $\tanh(d/2)\approx e^{b/2}/(2e^y)\ll1$ and thus $d\approx 2\tanh(d/2)\approx e^{-(y-b/2)}$.
We substitute the graph approximation for $d$ into the volume ratio in eq.\,\eqref{eq:PPW-bd} to express it in terms of $y$,
\begin{equation}
 \frac{\overline V_{\mathrm{PW}}(b,d)}{V_{1,1}(b)}
 =1-\left(\frac{2d}{b}\right)^3+o(1)
 =1-\max\!\left\{1-\frac{2y}{b},0\right\}^{3}+o(1).
 \label{eq:main-restricted-volume}
\end{equation}
Next, the trumpet amplitude \eqref{eq:elementary-gluing-amplitude} is $\mathcal{A}_b(T-y,T+y)=2K_0(x)$, where $x^2=8e^{-T}(\cosh y+\cosh(b/2))$.
Using the asymptotic formula
\begin{align}
    2K_0(x)&=
    \begin{cases}
        -\log x^2+O(1) & (x\to+0) \\
        \sqrt{2\pi/x}\,e^{-x}\bigl(1+O(x^{-1})\bigr) & (x\to\infty)
    \end{cases}
    ,
\end{align}
we get the relations\footnote{For the first relation, $0<x\leq4$ when $0<b<2T$ and $0\leq y\leq T$.
    The function $2K_0(x)+\log x^2$ is continuous on $0<x\leq4$ and has a finite limit as $x\to +0$, so it is bounded throughout this interval.
    For the second relation, $b=2T+s$ with $s>0$, so $x^2\geq4e^{s/2}$ and hence $x\geq2e^{s/4}\geq2+s/2$.
    The function $2\sqrt{x}\,e^x K_0(x)$ is continuous for $x\geq2$ and $2\sqrt{x}\,e^x K_0(x)\to\sqrt{2\pi}$ as $x\to\infty$, so it is bounded by a constant $C>0$.
    Hence $2K_0(x)\leq Cx^{-1/2}e^{-x}\leq Ce^{-s/2}$.}
\begin{align}
    \begin{gathered}
        \mathcal{A}_{b}(T-y,T+y)=T-\max\{y,b/2\}+O(1) \quad(0<b<2T), \\
        \mathcal{A}_{2T+s}(T-y,T+y)=O(e^{-s/2})\quad(s>0).
    \end{gathered}
\end{align}
We then split the integral \eqref{eq:graph-function-integral} at $b=2T$ and evaluate its leading term for $0\leq y\leq T$ in the late-time limit $T\to\infty$,
\begin{align}
    F_{\mathrm c}(y)
    &=-y\int_0^{2T} b\,db\,\mathcal{A}_b(T-y,T+y)\,\overline V_{\mathrm{PW}}(b,d)
      -y\int_{2T}^{\infty} b\,db\,\mathcal{A}_b(T-y,T+y)\,\overline V_{\mathrm{PW}}(b,d) \notag\\
    &=-y\int_0^{2T} db\,\bigl(T-\max\{y,b/2\}+O(1)\bigr)
        \left(\frac{b^3}{48}-\frac{\max\{b/2-y,0\}^3}{6}+O(b^2)\right)+O(yT^3) \notag\\[0.2em]
    &=-\frac{y}{60}\bigl(T^5-y^5-(T-y)^5\bigr)+O(yT^4).
    \label{eq:graph-function-connected}
\end{align}
In the first integral, we use the $O(b)$ error estimate for $\overline V_{\mathrm{PW}}(b,d)$ derived in Appendix A just before eq.\,\eqref{eq:VPW-bd}, so the error in $b\,\overline V_{\mathrm{PW}}(b,d)$ is $O(b^2)$ at large $b$.
In the second line, $\overline V_{\mathrm{PW}}(b,d)\leq V_{1,1}(b)=O(1+b^2)$ is also used to bound the second integral.

\paragraph{Disconnected slice.}
Both boundary lengths must exceed the total cut length $\ell+a$.
The shorter boundary length is $T-y$, so the length integral is restricted to $\ell<T-y-a$ in the product of the two wavefunctions \eqref{eq:half-disconnected-amplitude}.
The disconnected contribution is then
\begin{equation}
 F_{\mathrm d}(y)=\int_0^\infty a\,da
 \int_{-\infty}^{T-y-a}d\ell\,(\ell-T)
       \mathcal{A}_a(\ell,T-y)\mathcal{A}_a(\ell,T+y).
\end{equation}
On this integration domain, the leading term in the product of the two trumpet amplitudes is $\max\{\ell,0\}^2$ in the late-time limit.\footnote{Since $\ell+a\leq T-y\leq T+y$, the argument $x$ of $K_0$ in eq.\,\eqref{eq:elementary-gluing-amplitude} satisfies $4e^{-\ell}\leq x^2\leq16e^{-\ell}$ for either boundary length $\ell'=T\pm y$.
    For $\ell>0$, both amplitudes are $2K_0(x)=-\log x^2+O(1)=\ell+O(1)$, whereas for $\ell\to-\infty$ both decay exponentially.}
After we integrate over the allowed closed lengths with measure $a\,da$, the leading contribution in $T$ is
\begin{equation} \label{eq:graph-function-disconnected}
 F_{\mathrm d}(y)
 =\frac12\int_0^{T-y}d\ell\,(\ell-T)\ell^2(T-y-\ell)^2
 =-\frac{(T+y)(T-y)^5}{120},\qquad 0\leq y\leq T.
\end{equation}
Both graph functions vanish for $y>T$, whereas the finite-length kernels in eq.\,\eqref{eq:exact-direct-mean-integral} have smooth tails.

\paragraph{The total result.}
Both graph functions \eqref{eq:graph-function-connected}, \eqref{eq:graph-function-disconnected} vanish at $y=T$.
At the lower endpoint, the contribution to the cosine integral after two integrations by parts is $-\big((F_{\mathrm c})'(0) +(F_{\mathrm d})'(0)\big)/k^2$.
The connected derivative is zero.
In the disconnected integral, differentiating the upper limit $\ell=T-y-a$ contributes a minus sign, while the insertion $\ell-T$ equals $-a$ at $y=0$.
Hence, to the leading order,
\begin{equation}
 (F_{\mathrm d})'(0)
 =-\int_0^T a\,da\,(-a)(T-a)^2
 =\frac{T^5}{30}.
\end{equation}
At the upper endpoint $y=T$, only the connected cut contributes to the first derivative, with $(F_{\mathrm c}^{\mathrm{rg}})'(T)=T^5/12$.
Before averaging over the oscillations, we retain both endpoint contributions in eq.\,\eqref{eq:exact-direct-mean-integral}.
At fixed large $k=2\sqrt E$ and large $T$, the ribbon-graph correction is
\begin{align}
    \delta\langle L_{\mathrm{con}}\rangle_{1,\mathrm{rg}}
 =\frac{e^{-2S_0}T^5}{E}
   \left(\frac{\cos(kT)}{12}-\frac{1}{30}\right)
   +O_k\!\left(e^{-2S_0}T^4\right).
\end{align}
The remainder follows from one further integration by parts. The oscillatory term from the connected cut and the nonoscillatory term from the disconnected cut are thus of the same order before averaging.

For both the time and energy averages, we use a smooth, normalized window of fixed shape and compact support. At fixed $E$, the phase $kT=k^2t-k\log k^2$ has angular frequency $k^2$. A time window centered at $t$ with width $\Delta t$ spans many periods if $k^2\Delta t\to\infty$, while the fractional change in $T^5$ vanishes if $\Delta t/t\to0$. The time average therefore removes the oscillatory term to leading order.

The overline in \eqref{eq:intro-PW} denotes an average over $k$ at fixed physical time $t$. Center the window at a fixed large $k_0$ and write $T_0=k_0t-\log k_0^2$ and $E_0=k_0^2/4$. For a width proportional to $T_0^{-1/4}$, the fractional variation of $T^5/E$ across the window vanishes as $T_0\to\infty$. Over the same window $\partial_k(kT)=2kt-\log k^2-2\sim2T_0$, so the phase spans a growing number of periods. This average leaves the same leading contribution from the disconnected cut,
\begin{equation}
 \overline{\delta\langle L_{\mathrm{con}}\rangle}_{1,\mathrm{rg}}
 \sim-\frac{e^{-2S_0}}{30E_0}\,T_0^5 .
 \label{eq:PW-mean-leading-final}
\end{equation}
The averaged correction is small compared with the disk length $T_0$ for $1\ll T_0\ll E_0^{1/4}e^{S_0/2}$.
At $T_0\sim E_0^{1/4}e^{S_0/2}$, the extrapolated genus-one correction is of the same order as the disk length, so the expansion about the disk may break down.

\section{Discussion}
\label{sec:discussion}

In this paper, we study the bulk resolution of identity and the length of the connected component of PW geodesic timeslice.
We find the novel timescale $e^{S_0/2}$ where the baby universe emission becomes important. The full higher genus extension of this work will be presented in Ref.\,\cite{TBA}. Let us discuss the implications of our results.

\paragraph{Comparison with complexity measures.}

The Krylov basis is obtained by orthogonalizing successive powers of the Hamiltonian acting on an initial state.
The position expectation value in the Krylov basis of the time-evolved state is called spread complexity \cite{Balasubramanian:2022tpr}.
In the triple-scaling limit of double-scaled SYK, with suitable normalization of the bulk length, the spread complexity of the infinite-temperature thermofield double of the low-energy Hamiltonian is equal to the renormalized two-sided length on the JT disk \cite{Rabinovici:2023yex}.

A comparison between the Krylov state complexity and the length of geodesic slice in JT gravity was analyzed in Refs.\,\cite{Miyaji:2024ity, Balasubramanian:2024lqk, Miyaji:2025ucp}.
The Ref.\,\cite{Miyaji:2024ity} uses a microcanonical window with the central energy of the band denoted here by $E$.
For a thermofield double prepared in this narrow energy band, the correction to the disk length $T=2\sqrt E\,t-\log(4E)$ is
\begin{align}
 \langle\ell\rangle-T
 &=2\sqrt E\bigl(\langle t_\ell\rangle-t\bigr)
 =-\frac{2\sqrt E}{T_{\rm H}^2}\,t^3.
\end{align}
Thus the time scale where the wormhole becomes important is the Heisenberg time $T_H$.

Our calculation fixes the mean energy of the bra and ket and measures the open component of the PW cut.
At fixed large $E$ and $2\sqrt E\,t\gg\log(4E)$, $T\approx2\sqrt E\,t$, so our genus-one correction in eq.\,\eqref{eq:PW-mean-leading-final} is
\begin{align}
 \overline{\delta\langle L_{\mathrm{con}}\rangle}_{1,\mathrm{rg}}
 &\sim-\frac{16}{15}e^{-2S_0}E^{3/2}t^5.
\end{align}
Thus the two length corrections scale as $t^3$ and $t^5$, indicating our open geodesic observable does not correspond to the Krylov state complexity. This implies that geometric understanding of Krylov state complexity in Penington--Witten timeslice is more non-trivial, as it grows even after the saturation of connected geodesic length.

\paragraph{General gauge-invariant observables.}

In the Penington--Witten timeslice, the transition to white hole defined in Ref.\,\cite{Stanford:2022fdt} is absent.
This fact does not imply the absence of firewall in black hole, and it rather implies the importance of constructing more complicated observables that are invariant under topology-changing gauge-transformation, other than the open geodesic length.
The same is true for computational complexity of the time evolved TFD state as well as Krylov state complexity.

\acknowledgments

We would like to thank Misha Usatyuk for his collaboration at the initial stage.
We are also grateful to Sergio Aguilar, Pawel Caputa, Shanming Ruan, Douglas Stanford, Tadashi Takayanagi and Zhenbin Yang for helpful comments and discussions.
GPT-6 assisted with the literature search, cross-checking calculations, and refining the manuscript.
MM is supported by JSPS KAKENHI Grant Numbers 24K17044 and 25K00997.
KS is supported by Grant-in-Aid for JSPS Fellows No.~25KJ1498.
Research at Perimeter Institute is supported in part by the Government of Canada through the Department of Innovation, Science and Economic Development and by the Province of Ontario through the Ministry of Colleges and Universities.

\appendix

\section{The restricted WP volume from hyperbolic geometry}
\label{subsec:PW-minimal-geodesic}

To evaluate the genus-one contribution to the  length, we need the volume $\overline V_{\rm PW}(b,d)$ of the torus with one boundary \eqref{eq:Vgood-exact-main} for which the shorter connected cut is globally minimal, averaged over endpoint positions.
We compute this volume by finding the endpoint positions at which a disconnected cut in Fig.\,\ref{fig:PW-genus-one-cuts} (b,\,c) is shorter, proving that these positions form disjoint intervals, and integrating their widths over moduli.

\subsection{Connected and disconnected cuts}
\label{subsec:connected-disconnected-cuts}

At fixed $b$ and $d$, we seek the intervals $I_{\alpha,j}~(j=1,2)$ of endpoint positions $\vartheta$ for which a disconnected cut $\eta_{\alpha,j}\cup\,\alpha$ in Fig.\,\ref{fig:PW-genus-one-cuts} (b,\,c) is shorter than both connected geodesics $\gamma_+$, $\gamma_-$ in Fig.\,\ref{fig:PW-genus-one-cuts} (a).
For each cut $\eta_{\alpha,j}\cup\,\alpha$, we compute the geodesic length $\ell_{\alpha,j}:=\ell(\eta_{\alpha,j})$ of the open component $\eta_{\alpha,j}$ as a function of $\vartheta$, and solve $\ell_{\alpha,j}+a<\ell_+$ for $\vartheta$, where $a=\ell(\alpha)$ is the geodesic length of the closed component $\alpha$.

The two boundary-parallel geodesics $\gamma_+$, $\gamma_-$ from $p$ to $q$ pass around opposite sides of the trumpet (Fig.\,\ref{fig:PW-trumpet-setup}).
Let $p'=(0,x_1)$, $q'=(0,b/2+x_2)$ be the projections of $p$ and $q$ onto $B_b$, as in Fig.\,\ref{fig:PW-trumpet-setup} right.
The points $p'$, $q'$ divide $B_b$ into arcs of lengths $d$ and $b-d$.
For endpoints at radial distances $\sigma_1,\sigma_2$ from $B_b$, the hyperbolic distance satisfies
\begin{equation}
 \cosh\bigl(d_{\mathbb H^2}(p,q)\bigr)
 =\cosh\sigma_1\cosh\sigma_2\cosh\Delta x
  -\sinh\sigma_1\sinh\sigma_2,
 \label{eq:trumpet-cutoff-distance}
\end{equation}
where $\Delta x=d$ for $\gamma_+$ and $\Delta x=d-b$ for $\gamma_-$.
This distance asymptotes to $\sigma_1+\sigma_2+2\log\sinh(|\Delta x|/2)+o(1)$ as $\sigma_1,\sigma_2\to\infty$.
Both lengths have the same radial term $\widehat\sigma_+=\sigma_1+\sigma_2+2\log\epsilon$ after renormalization, so they increase with $|\Delta x|$ as in eq.\,\eqref{eq:ell-ellprime-exact}.
Since $d\leq b-d$, $\gamma_+$ is at least as short as $\gamma_-$.

\begin{figure}[!htbp]
 \centering
 \includegraphics{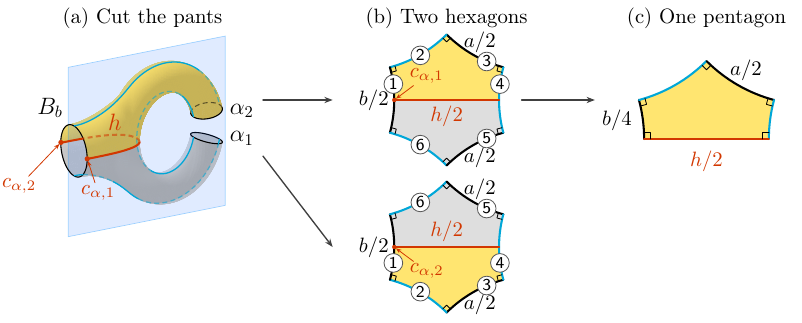}
 \par\smallskip
 {\small (d) Hexagons in the universal cover\par}
 \includegraphics[width=.94\linewidth]{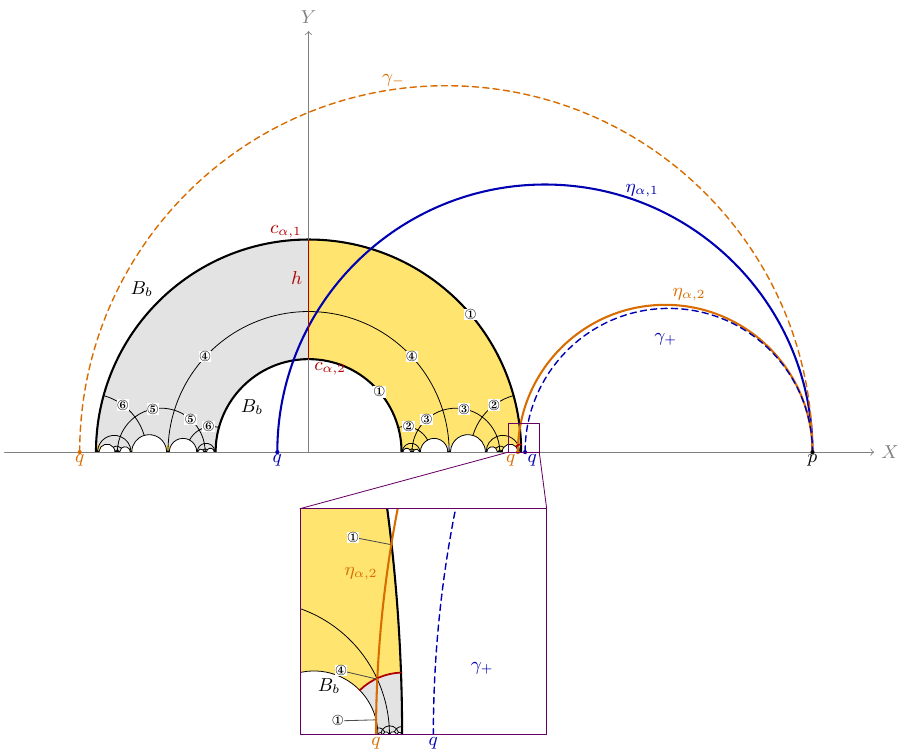}
 \caption{(a) The transparent blue surface divides $P(b,a,a)$ into two hexagons.
 (b) Each hexagon contains one edge of length $b/2$ (\ding{172}) and two edges of length $a/2$ (\ding{174}, \ding{176}).
 The red geodesic of length $h/2$ bisects each hexagon, and one of its endpoints on \ding{172} is either $c_{\alpha,1}$ or $c_{\alpha,2}$.
 (c) By taking the upper yellow part above the red geodesic, one obtains the pentagon which contains the three sides in eq.\,\eqref{eq:pants-reference-pentagon}.
 (d) The universal cover $\mathbb{H}^2$ of the surface in (a), tiled with the copies of hexagon in (b).
 Corresponding edges in (b) and on this plane carry the same number.
 The red segment of length $h/2$ in (b) runs from edge 1 to edge 4, where it meets its reflected copy in (d).
 The blue and orange geodesics start at the same $p$ in the trumpet and reach two copies of $q$, each beyond a different copy of $B_b$.}
 \label{fig:PW-pants-decomposition}
\end{figure}

\begin{figure}[tbp]
 \centering
 \includegraphics[width=12.5cm]{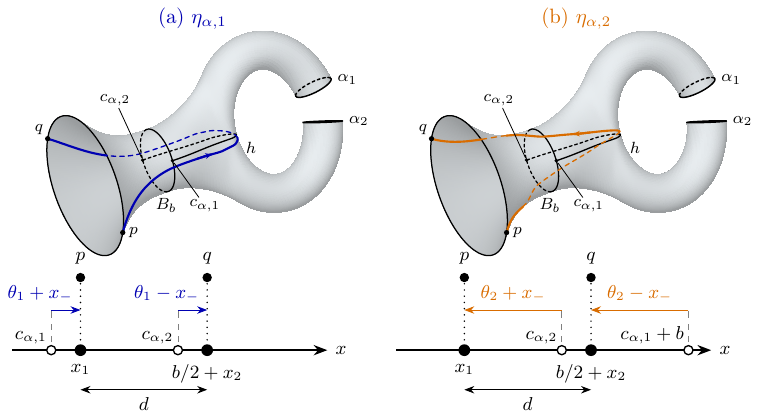}
 \caption{Schematic representatives of the two open arcs after cutting along $\alpha$.
 The black arc of length $h$ meets $B_b$ at the marked points $c_{\alpha,1}$ and $c_{\alpha,2}$.
 The blue and orange paths join the same endpoints $p,q$ and cross $B_b$ away from the marked points.
 The arrows on the two coordinate axes show the signed displacements from the two feet to the projected endpoints.
 Translating the endpoints changes $\theta_j$ at fixed $x_-$ and $d$.}
 \label{fig:PW-pants-channels}
\end{figure}

So far eq.\,\eqref{eq:trumpet-cutoff-distance} tells us only about the lengths of the connected geodesics $\gamma_+$, $\gamma_-$.
We next compute the length of disconnected geodesics $\eta_{\alpha,1}\cup\,\alpha$, $\eta_{\alpha,2}\cup\,\alpha$ to compare their lengths with $\ell_{\pm}=\ell(\gamma_{\pm})$.
To this end, we use the universal cover of the surface in the following.
After cutting the surface along $\alpha$, the two copies of $\alpha$ and the geodesic boundary $B_b$ form the pair of pants $P(b,a,a)$ in Fig.\,\ref{fig:PW-pants-decomposition} (a).
The red line is the geodesic of length $h$, crossing with $B_b$ orthogonally at both endpoints $c_{\alpha,1}$, $c_{\alpha,2}$.
$P(b,a,a)$ can be divided into the pair of hexagons in Fig.\,\ref{fig:PW-pants-decomposition} (b) by the blue surface.
In each hexagon, the red geodesic of length $h/2$ splits it into the two pentagons, one of which is shown in Fig.\,\ref{fig:PW-pants-decomposition} (c).
In the resulting pentagon, each length combines to satisfy the pentagon identity \cite{Buser:2010}
\begin{equation}
 \sinh\frac b4\,\sinh\frac h2=\cosh\frac a2 .
 \label{eq:pants-reference-pentagon}
\end{equation}
Figure~\ref{fig:PW-pants-channels} illustrates the two paths of Fig.\,\ref{fig:PW-genus-one-cuts} (b,c) again with $h$ made explicit.
From $p$ to $q$, the blue path follows the arc of length $h$ from $c_{\alpha,1}$ to $c_{\alpha,2}$, and the orange path follows it in reverse direction.
For $\eta_{\alpha,j}$, the two arrows above the $x$ axis in the lower panel of Fig.\,\ref{fig:PW-pants-channels} run from $c_{\alpha,j}$ to $p'$ at $x_1$ and from $c_{\alpha,j}+b/2$ to $q'$ at $b/2+x_2$.

Using eq.\,\eqref{eq:global-vartheta-main} with $\theta_j=\vartheta-c_{\alpha,j}\in(-b/2,b/2]$, we get
\begin{align}
 x_1-c_{\alpha,j}&=\theta_j+x_-,
 \qquad
 (b/2+x_2)-(c_{\alpha,j}+b/2)=\theta_j-x_- .
 \label{eq:diplacement-on-bb}
\end{align}
For each of the two paths in Fig.\,\ref{fig:PW-pants-channels}, we need the renormalized geodesic length $\ell_{\alpha,j}$ to decide whether $\ell_{\alpha,j}+a<\ell_+$.
To compute them, let us move on to the universal cover of the original surface as mentioned earlier.
            By the uniformization theorem \cite[Sec.~IV.4]{FarkasKra:1992}, the universal cover of the surface in Fig.\,\ref{fig:PW-trumpet-setup} left is isometric to the hyperbolic plane $\mathbb{H}^2$.
            Indeed, Fig.\,\ref{fig:PW-pants-decomposition} (d) shows this universal cover in the upper half-plane $Y>0$ with the hyperbolic metric
            \begin{align}
                g_{\mathbb{H}^2}=\frac{1}{Y^2}(dX^2+dY^2).
            \end{align}
            Each hexagon in Fig.\,\ref{fig:PW-pants-decomposition} (d) is a copy of one of the two hexagons in Fig.\,\ref{fig:PW-pants-decomposition} (b).
            The blue geodesic $\eta_{\alpha,1}$ and the orange geodesic $\eta_{\alpha,2}$ start at the same $p$ and end at different copies of $q$.
            The uncolored regions are the copies of trumpet in the original geometry.

            For $\eta_{\alpha,1}$, we place the red geodesic of length $h$ on the $Y$ axis with its upper endpoint at $c_{\alpha,1}=(0,1)$\footnote{There are infinitely many ways to tile $\mathbb{H}^2$ with the hexagons, but we can choose the specific one by applying a suitable isometric (M\"{o}bius) transformation.}.
            Its lower endpoint $c_{\alpha,2}=(0,Y_2)$ lies a hyperbolic distance $h$ below $c_{\alpha,1}$.
            Since the hyperbolic line element is $dY/Y$ along the $Y$ axis,\footnote{The curve $\gamma(t)=(0,t)$ has velocity $\dot{\gamma}(t)=(0,1)$.
                For $0<t_1<t_2$, its hyperbolic length is
                \begin{align}
                    \int_{t_1}^{t_2}\!\sqrt{g_{\mathbb{H}^2}(\dot{\gamma}(t),\dot{\gamma}(t))}\,dt=\int_{t_1}^{t_2}\frac{dt}{t}=\log\frac{t_2}{t_1}.
                \end{align}}
            \begin{align}
                h=-\log Y_2,
                \label{eq:hyperbolic-arclength-on-y}
            \end{align}
            and thus $c_{\alpha,2}=(0,e^{-h})$.
            In the upper half-plane, the geodesic that is perpendicular to the $Y$ axis and crosses it at $(0,R)$ is the semicircle $X^2+Y^2=R^2$.
            The blue geodesic $\eta_{\alpha,1}$ therefore crosses $B_b$ first on $X^2+Y^2=1$ and then on $X^2+Y^2=e^{-2h}$.

            The actual endpoints $p$, $q$ lie on the asymptotic boundary ($Y=0$ boundary on the universal cover), but we first introduce the cutoff $\epsilon$ to regularize the divergent geodesic length.
            For $p=(X_p,Y_p)$ and $q=(X_q,Y_q)$ the exact distance is
            \begin{align}
                \cosh d_{\mathbb{H}^2}(p,q)
                =1+\frac{(X_p-X_q)^2+(Y_p-Y_q)^2}{2Y_pY_q}.
                \label{eq:pants-half-plane-distance}
            \end{align}

            In Fig.\,\ref{fig:PW-pants-decomposition}(d), we choose the specific copy of $p$ to be outside the unit semicircle $B_b$, and take it as the starting point for both geodesics $\eta_{\alpha,1}$, $\eta_{\alpha,2}$.
            The highest point of this semicircle is $c_{\alpha,1}=(0,1)$.
            The coordinate of this $p$ on $\mathbb{H}^2$ can be calculated as follows.
            Suppose $p'$ is the projection of $p$ onto one copy of $B_b$ (on the semicircle $X^2+Y^2=1$).
            The arclength from $c_{\alpha,1}$ to $p'$ is $x_1-c_{\alpha,1}$ by eq.\,\eqref{eq:diplacement-on-bb}, so its coordinate is\footnotemark
            \begin{align}
              p'=\Big(\tanh(x_1-c_{\alpha,1}),\,\frac{1}{\cosh(x_1-c_{\alpha,1})}\Big).
            \end{align}
            \footnotetext{On the unit semicircle, $Y=\sqrt{1-X^2}$ and $dY/dX=-X/Y$.
                At each point $(X,Y)$ along the unit semicircle $B_b$ from $(0,1)$ to $p'$, the tangent vector is $(1,dY/dX)$, with hyperbolic norm
                \begin{align}
                    \sqrt{\frac{1+(dY/dX)^2}{Y^2}}
                    &=\frac{\sqrt{X^2+Y^2}}{Y^2}=\frac{1}{1-X^2}.
                \end{align}
                The arclength from the vertex $(0,1)$ to $p'=(X_{p'},Y_{p'})$ therefore satisfies
                \begin{align}
                    x_1-c_{\alpha,1}&=\int_0^{X_{p'}}\frac{dX}{1-X^2}=\arctanh X_{p'}.
                \end{align}
                Hence $X_{p'}=\tanh(x_1-c_{\alpha,1})$, and $Y_{p'}=\sqrt{1-X_{p'}^2}=1/\cosh(x_1-c_{\alpha,1})$.}
            Now, take a geodesic that crosses $B_b$ (on the semicircle $X^2+Y^2=1$) at $p'$ orthogonally.
            The point $p$ is away from $p'$ by a hyperbolic distance $\sigma_1$ along this geodesic, so its coordinate is
            \begin{align}
                (X_p,Y_p)&=\frac{1}{\cosh(x_1-c_{\alpha,1})-\tanh\sigma_1}\Big(\sinh(x_1-c_{\alpha,1}),\,\frac{1}{\cosh\sigma_1}\Big).
                \label{eq:pants-unit-semicircle-p}
            \end{align}

            Similarly, to determine the coordinate of $q$ for the blue geodesic $\eta_{\alpha,1}$ in Fig.\,\ref{fig:PW-pants-decomposition}(d), we use the semicircle $B_b$ with highest point $c_{\alpha,2}=(0,e^{-h})$.
            Suppose $q'$ is the projection of $q$ onto one copy of $B_b$ (on the semicircle $X^2+Y^2=e^{-2h}$).
            The displacement from $c_{\alpha,2}$ to $q'$ is $\theta_1-x_-$ by eq.\,\eqref{eq:diplacement-on-bb}, so its coordinate is
            \begin{align}
              q'=e^{-h}\Big(-\tanh(\theta_1-x_-),\,\frac{1}{\cosh(\theta_1-x_-)}\Big).
            \end{align}
            At $q'$, the geodesic to $q$ is perpendicular to $B_b$ (the semicircle $X^2+Y^2=e^{-2h}$).
            The point $q$ is inside this semicircle and is away from $q'$ by a hyperbolic distance $\sigma_2$ along this geodesic, so its coordinates are
            \begin{align}
                (X_q,Y_q)&=\frac{e^{-h}}{\cosh(\theta_1-x_-)+\tanh\sigma_2}\Big(-\sinh(\theta_1-x_-),\,\frac{1}{\cosh\sigma_2}\Big).
                \label{eq:pants-half-plane-endpoints}
            \end{align}

            For $j=1$, we substitute the coordinates in eqs.\,\eqref{eq:pants-unit-semicircle-p} and \eqref{eq:pants-half-plane-endpoints} into eq.\,\eqref{eq:pants-half-plane-distance} and take $\epsilon\to0$ with each $\sigma_i+\log\epsilon$ fixed.
            \begin{align}
                e^{\ell_a(\theta_1)-\widehat{\sigma}_+}
                =\lim_{\epsilon\to0}2e^{-\sigma_1-\sigma_2}\cosh d_{\mathbb{H}^2}(p,q)
                =\Bigl(\sinh\frac{h}{2}\cosh x_-+\cosh\frac{h}{2}\cosh\theta_1\Bigr)^2.
                \label{eq:pants-distance-before-factorization}
            \end{align}
            For $\eta_{\alpha,2}$ the same formula holds with $\theta_1$ replaced by $\theta_2$.\footnote{With the red arc of length $h$ in the enlarged view at the bottom of Fig.\,\ref{fig:PW-pants-decomposition}(d) along the $Y$ axis, the coordinates of both endpoints become
                \begin{align}
                    (X_p,Y_p)&=\frac{1}{\cosh(\theta_2+x_-)-\tanh\sigma_1}\Big(\sinh(\theta_2+x_-),\,\frac{1}{\cosh\sigma_1}\Big),\\
                    (X_q,Y_q)&=\frac{e^{-h}}{\cosh(\theta_2-x_-)+\tanh\sigma_2}\Big(-\sinh(\theta_2-x_-),\,\frac{1}{\cosh\sigma_2}\Big).
                \end{align}
            }
We thus recover eq.\,\eqref{eq:pants-distance-compact} \cite[Appendix B]{Stanford:2022fdt}.
The length $\ell_a(\theta_j)$ is independent of the twist used to glue the two boundaries of length $a$.
For each path $\eta_{\alpha,j}$, the possible windings around $B_b$ have lengths $\ell_a(\theta_j+nb)$, $n\in\mathbb{Z}$.
In eq.\,\eqref{eq:pants-distance-before-factorization}, the winding enters only through $\cosh(\theta_j+nb)$, so the shortest path is obtained by choosing $\theta_j\in(-b/2,b/2]$.

The condition that the disconnected cut is shorter than the connected geodesic is $\ell_a(\theta_j)+a<\ell$.
Since the common radial term $\widehat\sigma_+$ cancels from this inequality, this condition is equivalent to $\cosh\theta_j<R(a;b,d)$ with $R$ as in eq.\,\eqref{eq:R-finite-b}.
At fixed $b$ and $d$, varying $\vartheta$ moves the endpoints $p$ and $q$ together around the boundary while keeping their projected separation fixed. For each choice $(j=1,2)$, the disconnected cut ($\eta_{\alpha,j}\cup\,\alpha$) is shorter than the connected cut precisely when
\begin{equation}
    |\theta_j|<\Theta_{\rm PW}(a;b,d),
\qquad
\theta_j=\vartheta-c_{\alpha,j}\pmod b
\end{equation}
where $\theta_j$ is chosen in $(-b/2,b/2]$. We denote this interval of values of $\vartheta$ by $I_{\alpha,j}$. Its center $\theta_j=0$ is $\vartheta=c_{\alpha,j}$, and its half-width is $\Theta_{\rm PW}(a;b,d)$, as defined in eq.\,\eqref{eq:ThetaR-main}.
An interval is empty when $R\leq1$.

\subsection{Disjoint excluded intervals}
\label{subsec:gap-intervals}

To prove that the intervals $I_{\alpha,j}$ are disjoint, we use the pairwise disjoint gap intervals on $B_b$ in the McShane--Mirzakhani boundary decomposition \cite[Secs.~3--4]{Mirzakhani:2007simple}.
At fixed hyperbolic metric, each unoriented essential simple closed geodesic $\alpha$, of length $a_\alpha$, determines two gap intervals $G_{\alpha,1},G_{\alpha,2}$ on $B_b$,
defined by set of points on $B_b$ from which perpendicular geodesic intersects with $B_b$ again without any self-intersection.

\begin{figure}[t]
 \centering
 \includegraphics[width=12.5cm]{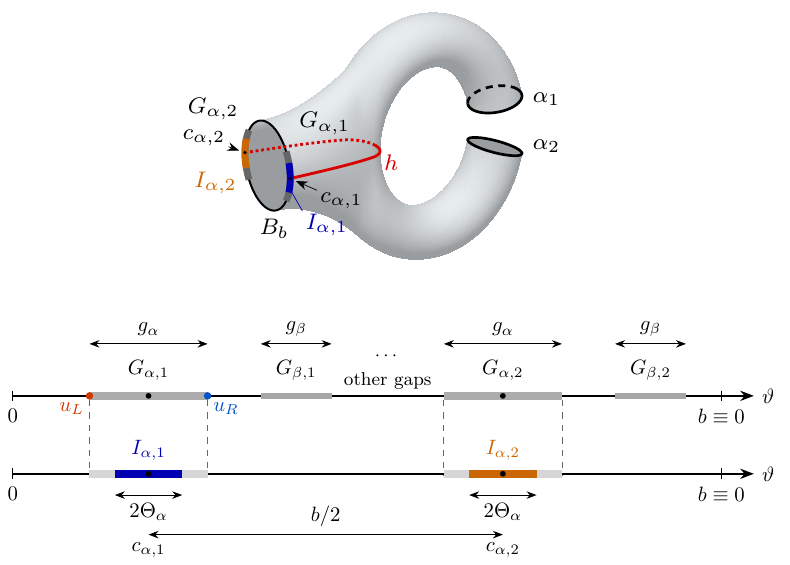}
 \caption{The gap intervals $G_{\alpha,1}$ and $G_{\alpha,2}$ on $B_b$.
 The rays perpendicular to $B_b$ at $u_L$ (red) and $u_R$ (blue) start at the ends of a gap interval and spiral toward the two copies of $\alpha$.
 The black perpendicular joins the centers of $G_{\alpha,1}$ and $G_{\alpha,2}$.
 The colored segment inside marks the interval $I_{\alpha,j}$ where the cut $\eta_{\alpha,j}\cup\,\alpha$ is shorter than $\gamma_+$.
 The two colored intervals have total width $4\Theta_\alpha$, where $\Theta_\alpha=\Theta_{\rm PW}(a_\alpha;b,d)$.}
 \label{fig:gap-intervals}
\end{figure}

The geodesic rays that start at the two ends of each gap interval perpendicular to $B_b$ spiral toward the two copies of $\alpha$ in $P(b,a_\alpha,a_\alpha)$.
Reflection symmetry centers the gaps at $c_{\alpha,1},c_{\alpha,2}$, and each has full width
\begin{equation}
 g_\alpha=\log\frac{e^{b/2}+e^{a_\alpha}}
                       {e^{-b/2}+e^{a_\alpha}} .
 \label{eq:single-gap-width}
\end{equation}
Figure~\ref{fig:gap-intervals} shows the arc of length $h$ joining $c_{\alpha,1}$ and $c_{\alpha,2}$.

In the arclength coordinate $\vartheta$ of eq.\,\eqref{eq:global-vartheta-main}, the midpoint $\theta_j=0$ of $I_{\alpha,j}$ lies at $\vartheta=c_{\alpha,j}$ because $\theta_j=\vartheta-c_{\alpha,j}$, so it coincides with the midpoint of $G_{\alpha,j}$.
Since the centers coincide, it suffices to show that the half-width $\Theta_{\rm PW}(a_\alpha;b,d)$ of $I_{\alpha,j}$ in eq.\,\eqref{eq:ThetaR-main} is smaller than the half-width $g_\alpha/2$ of $G_{\alpha,j}$ in eq.\,\eqref{eq:single-gap-width}.
To locate the widest interval, we differentiate $R$ in eq.\,\eqref{eq:R-finite-b} with respect to $d$ at fixed $a,b$,
\begin{equation}
 \partial_d R(a;b,d)=
 \frac{e^{-a/2}\cosh(d/2)+\sinh(h/2)\sinh x_-}
      {2\cosh(h/2)}>0,
 \qquad 0<d\leq b/2 .
 \label{eq:R-monotone-in-d}
\end{equation}
Thus the half-width $\Theta_{\rm PW}(a;b,d)$ of $I_{\alpha,j}$ is largest at $d=b/2$, where $x_-=0$.
At this separation we compare $R(a_\alpha;b,b/2)$ with $\cosh(g_\alpha/2)$ using eqs.\,\eqref{eq:pants-reference-pentagon} and \eqref{eq:single-gap-width},
\begin{equation}
 \cosh(g_\alpha/2)-R(a_\alpha;b,b/2)
 =2\tanh(h/2)>0 .
 \label{eq:exact-gap-containment-identity}
\end{equation}
Since $\arccosh$ is increasing, $\Theta_{\rm PW}(a_\alpha;b,d)<g_\alpha/2$ whenever the excluded interval is nonempty.
Consequently, the intervals on which distinct disconnected cuts have total length less than $\ell$ are disjoint, so we can add their widths without double counting.

\subsection{The restricted volume and its large-$b$ limit}

To compute the restricted volume $\overline V_{\rm PW}(b,d)$ in eq.\,\eqref{eq:Vgood-exact-main}, we subtract from the full torus volume the contribution from endpoint positions for which a disconnected cut is shorter than $\ell$.
On each torus, the intervals $I_{\alpha,j}$ are disjoint, so the fraction of such positions is the sum of their widths divided by the boundary length $b$.
For a closed geodesic of length $a$, each of the disjoint intervals $I_{\alpha,1}$ and $I_{\alpha,2}$ has width $2\Theta_{\rm PW}(a;b,d)$ by eq.\,\eqref{eq:ThetaR-main}.
Together they occupy a fraction $F(a):=4\Theta_{\rm PW}(a;b,d)/b$ of one period.
To integrate this fraction over torus moduli, we mark one unoriented essential simple closed curve and cut the torus along it.
All such curves lie in one mapping class group orbit.
At fixed $a,b$, the pair of pants has no moduli, so the only remaining parameter is the internal twist of period $a$.
The standard orbifold measure is therefore $a\,da/2$, including the factor $1/2$ for exchanging the two copies of the unoriented curve.
In the convention of eq.\,\eqref{eq:V11-standard-convention},
\begin{equation}
 \int_{\mathcal M_{1,1}(b)}dV_{\rm WP}\sum_\alpha F(a_\alpha)
 =\frac12\int_0^\infty a\,da\,F(a).
 \label{eq:V11-kappa}
\end{equation}

With $F(a)=4\Theta_{\rm PW}(a;b,d)/b$, the integral in eq.\,\eqref{eq:V11-kappa} counts the volume where a disconnected cut is shorter than $\ell$.
The remaining volume is therefore
\begin{align}
 \overline V_{\rm PW}(b,d)
 =\frac{b^2+4\pi^2}{48}
  -\frac2b\int_0^\infty a\,da\,\Theta_{\rm PW}(a;b,d),
\end{align}
in agreement with eq.\,\eqref{eq:Vgood-exact-main}.
Here $1/b$ normalizes the average over endpoint positions, and $a\,da/2$ is the measure on torus moduli after integration over the twist.

Only $a<d$ contributes to the integral in eq.\,\eqref{eq:Vgood-exact-main}.
To see this, suppose $I_{\alpha,j}$ is nonempty.
Then $R$ in eq.\,\eqref{eq:R-finite-b} satisfies
\begin{align}
 \tfrac12e^{\Theta_{\rm PW}}<\cosh\Theta_{\rm PW}
 =R(a;b,d)<e^{-a/2}\sinh(d/2)<\tfrac12e^{(d-a)/2}.
 \label{eq:PW-width-upper-bound}
\end{align}
A nonempty $I_{\alpha,j}$ therefore requires $a<d$, so $\Theta_{\rm PW}(a;b,d)=0$ for $a\geq d$.

We now consider the restricted volume as $b\to\infty$ at fixed ratio $0<d/b\leq1/2$.
By eq.\,\eqref{eq:ell-ellprime-exact}, $(\ell'-\ell)/b=1-2d/b+o(1)$ in this limit, which does not cover $d=O(1)$ as $b$ grows.
For $0\leq a\leq d$, the coefficients in eq.\,\eqref{eq:pants-distance-before-factorization} remain bounded because $\sinh(h/2)=\cosh(a/2)/\sinh(b/4)$ and $x_-=(b-2d)/4$.
In particular, $\sinh(h/2)\cosh x_-=O(1)$ and $1\leq\cosh(h/2)=O(1)$ uniformly over this range of $a$.
The two lengths consequently satisfy
\begin{align}
 \ell_a(\theta_j)-\widehat\sigma_+=2|\theta_j|+O(1),
 \qquad \ell-\widehat\sigma_+=d+O(1),
\end{align}
so the width of $I_{\alpha,j}$ satisfies $2\Theta_{\rm PW}(a;b,d)=d-a+O(1)$ uniformly for $0\leq a\leq d$ and vanishes for $a\geq d$.
The resulting error in the volume in eq.\,\eqref{eq:Vgood-exact-main} is $b^{-1}\int_0^d a\,O(1)\,da=O(d^2/b)=O(b)$, which is negligible compared to $b^2$.
Since $\int_0^d a(d-a)\,da=d^3/6$, the restricted volume and its fraction in eq.\,\eqref{eq:main-restricted-volume} are
\begin{align}
 \overline V_{\rm PW}(b,d)
 &=\frac{b^2}{48}-\frac{d^3}{6b}+o(b^2),
 \label{eq:VPW-bd}\\
 \frac{\overline V_{\rm PW}(b,d)}{V_{1,1}(b)}
 &=1-\left(\frac{2d}{b}\right)^3+o(1).
 \label{eq:PPW-bd}
\end{align}
At $d=b/2$, the leading $b^2$ terms in eq.\,\eqref{eq:VPW-bd} cancel, but the finite-$b$ volume entering the length moments in Appendix~\ref{app:finite-b-moments} is positive.

\section{The restricted volume from ribbon graphs}
\label{sec:graph-counting-genus-one}

We derive the $(2d/b)^3$ term in eq.\,\eqref{eq:PPW-bd} directly from the metric ribbon graph of a torus with one boundary.

\subsection{Graph geometry and Weil--Petersson measure}

A spine of a surface with boundary is an embedded graph onto which the surface deformation retracts: the surface can be continuously collapsed onto the graph while keeping every point of the graph fixed.
For the hyperbolic surface considered here, we use the cut locus of $B_b$, consisting of points joined to $B_b$ by at least two distinct shortest geodesic segments \cite[Sec.~2.2]{Do:2010asymptotic}.
The surface orientation induces a cyclic ordering of the incident edge ends (half-edges) at each vertex; a graph equipped with these orders is a ribbon graph.
Thickening theta graph replaces each vertex by a disk and each edge by a band attached in the prescribed order, recovering the topology of the oriented surface.
A ribbon diagram depicts this thickening by disks and bands.

A metric ribbon graph additionally assigns a positive length to each edge.
To obtain these lengths from the hyperbolic surface, draw all shortest geodesic segments from the spine vertices to $B_b$ and cut along them.
Each resulting hexagon contains one spine edge and two equal sides on $B_b$; their common length is the assigned edge length.
Thus the $y_i$ used below are lengths of boundary intervals and need not equal the hyperbolic lengths of the embedded spine edges at finite $b$.

\begin{figure}[t]
            \centering
            \includegraphics[width=12cm,clip]{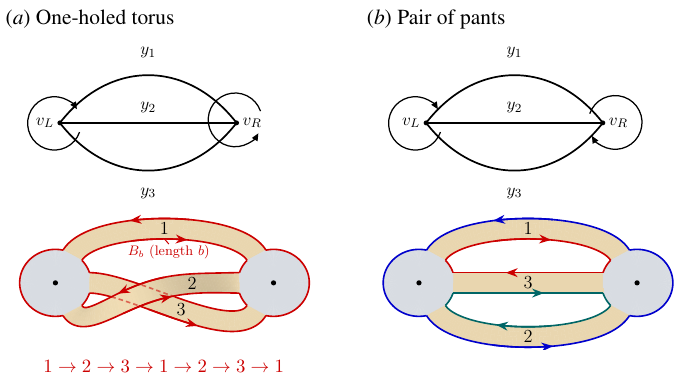}
            \caption{
            Upper: The theta graph with edge lengths $y_1,y_2,y_3$ and vertices $v_L,v_R$. The cyclic ordering at each vertex is specified as angle. Depending on the ordering, we have (a) one-holed hyperbolic torus and (b) pair of pants geometry. Lower: Metric ribbon graph by thickening the theta graph. In one-holed torus, the boundary is connected and equal to $B_b$ with length $b=2(y_1+y_2+y_3)$.}
            \label{fig:b-theta-thickening}
        \end{figure}

The generic spine of a hyperbolic torus with one boundary is trivalent and has the theta-graph form shown in Fig.\,\ref{fig:b-theta-thickening}.
Higher-valent spines occur on lower-dimensional strata and do not contribute to the volume integral.
The order of the three bands around the two vertex disks determines how many boundary circles the thickened surface has.
We label the edges of lengths $y_1,y_2,y_3>0$ in the cyclic order $(1,2,3)$ at both vertices.
With this order, the boundary follows $1,2,3,1,2,3$ in a single circuit, as shown in the lower half of Fig.\,\ref{fig:b-theta-thickening}(a).
Since the Euler characteristic is $2-3=-1$, the surface is a torus with one boundary.
If the order is reversed at just one vertex, the boundary splits into three circuits along the pairs of edges $(1,2)$, $(2,3)$, and $(3,1)$, so the same graph thickens to a sphere with three boundaries.

At fixed positive ratios $y_i/b$, the hyperbolic surface, with all lengths divided by $b$, converges to the metric ribbon graph with edge lengths $y_i/b$ as $b\to\infty$.
The leading cut lengths can therefore be computed in the graph metric.
The Weil--Petersson measure then has constant leading density in the edge coordinates \cite{Do:2010asymptotic}.

Since the boundary traverses each edge twice,
\begin{equation}
 2(y_1+y_2+y_3)=b.
 \label{eq:theta-graph-perimeter}
\end{equation}
The independent coordinates fill the triangle $y_1,y_2>0$, $y_1+y_2<b/2$, with $y_3=b/2-y_1-y_2$.
Cyclic edge relabelings contribute a factor $1/3$ \cite[Sec.~3.2.2]{Stanford:2022fdt}.
In the standard orbifold convention, the symmetry that exchanges the two vertices contributes another factor $1/2$.
Thus the density is $1/6$, and
\begin{align}
 V_{1,1}^{\rm rg}(b)
 &=\frac16\int_{y_i>0}dy_1\,dy_2\,dy_3\,
       \delta\!\left(y_1+y_2+y_3-\frac b2\right)
 =\frac16\frac{b^2}{8}=\frac{b^2}{48}.
 \label{eq:theta-graph-unrestricted-volume}
\end{align}
This reproduces the leading term of eq.\,\eqref{eq:V11-standard-convention}.\footnote{
At finite $b$, the orbifold WP measure is $\frac16J_b\,dy_1dy_2$, where $J_b=(1-e^{-b})/\prod_{i=1}^3(1-e^{-(b/2-y_i)})$ and $\sum_i y_i=b/2$.
The exact volume of the edge-length simplex with this measure is $V_{1,1}(b)=b^2/48+\pi^2/12$.
For the restricted volume, we impose the exact hyperbolic PW condition and expand only after integration,
\begin{align*}
\overline V_{\rm PW}(b,\lambda b)
&=b^2\left(\frac1{48}-\frac{\lambda^3}{6}\right)
+\pi^2\left(\frac1{12}+\frac{\lambda}{4}\right)+O(b^{-1}),\\
\overline V_{\rm PW}(b,b/2)
&=\frac{\pi^2}{4}+O(b^{-1}).
\end{align*}
The first line holds for fixed $\lambda=d/b\in(0,1/2)$ as $b\to\infty$; the endpoint in the second line must be evaluated separately.
}

\subsection{When a disconnected cut is shorter than $d$}

\begin{figure}[t]
            \centering
            \includegraphics{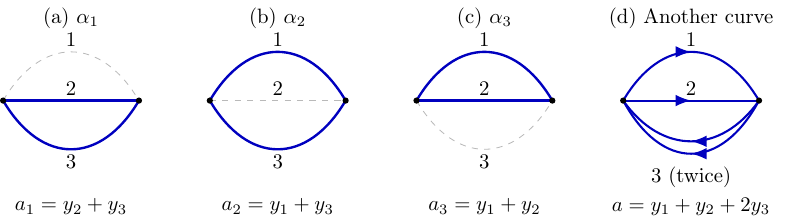}
            \caption{Closed curves on the theta graph.
            (a)--(c) show the three cycles $\alpha_i$, with the omitted edge dashed.
            The numbers $1,2,3$ identify the edges of lengths $y_1,y_2,y_3$ in Fig.\,\ref{fig:b-theta-thickening}(a).
            In (d), a different curve follows edges $1,3,2,3$ in that order, using all three edges and edge $3$ twice.
            The two lines along edge $3$ are separated for visibility.
            The drawings show the curves after contraction onto the graph, where distinct portions of a simple curve on the surface can meet at a vertex.}
            \label{fig:theta-closed-curves}
        \end{figure}

If a disconnected cut is shorter than $d$, its closed component must have length $a<d$.
The three embedded cycles $\alpha_i$ of the theta graph omit edge $i$ and have lengths
\begin{equation}
 a_i=y_j+y_k=\frac b2-y_i,
 \qquad \{i,j,k\}=\{1,2,3\}.
 \label{eq:theta-cycle-lengths}
\end{equation}
Only these three cycles $\alpha_i$ can represent an essential simple closed geodesic of length $a<d$.
Under the deformation retraction onto the spine, each closed curve is represented by a closed path.
Whenever the path follows an edge and immediately retraces it, we can omit both steps without changing the homotopy class.
A reduced path using only two edges winds around one cycle $\alpha_i$, and simplicity excludes multiple windings.
Every other essential simple curve uses all three edges, so
\begin{equation}
 a\geq y_1+y_2+y_3=\frac b2\geq d.
 \label{eq:nonbasic-curve-lower-bound}
\end{equation}
For example, the curve in Fig.\,\ref{fig:theta-closed-curves} (d) passes through edge $3$ twice, but it uses all three edges and hence satisfies eq.\,\eqref{eq:nonbasic-curve-lower-bound}.

For a fixed metric ribbon graph, we vary the common position of
$p,q$ while keeping their projected separation $0<d\leq b/2$
along $B_b$ fixed.
We determine when a disconnected cut is shorter than the
boundary-parallel connected cut.
Let $I\subset B_b$ be the oriented boundary arc of length $d$
between the projections of $p$ and $q$.
Its projection onto the spine represents the connected cut.
This path has length $d$, with each traversal of an edge segment
counted separately.
\begin{figure}[t]
	\begin{center}
        \includegraphics[width=6cm,clip]{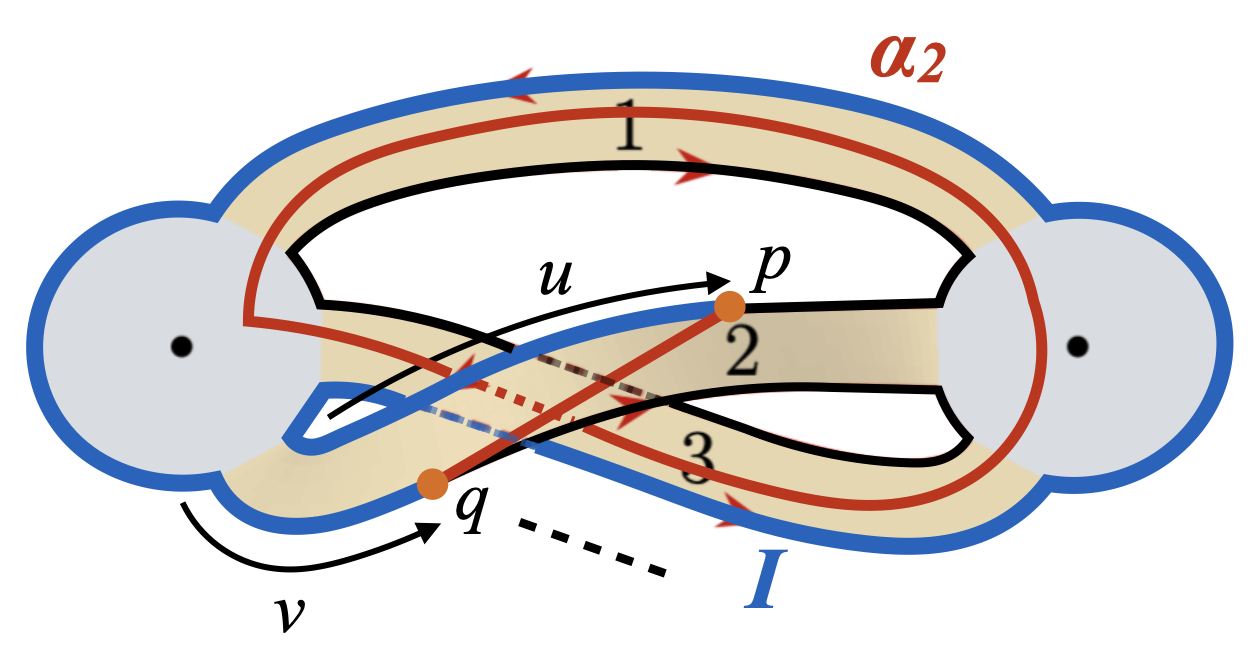}
            \caption{The boundary interval $I$ (blue) and a shorter disconnected cut (red) on the metric ribbon graph.}
            \label{fig:disconnected}
    \end{center}
\end{figure}

First suppose that the projection of $I$ traverses each point of edge at most once. We show that no disconnected separating
cut can then have total graph length less than $d$. Choose any interior point of a traversed edge segment and draw a
transverse arc across the corresponding edge band. Since $I$ passes along only one side of the band at this point,
one endpoint of the transverse arc lies on $I$, while the other
lies on the complementary boundary arc. Any cut separating these
two boundary arcs must intersect the transverse arc; otherwise,
the transverse arc would still connect them after cutting. Thus, the projection of at least
one component of the cut must pass through that point.
Therefore the total graph length of the cut is at least $d$.

A shorter disconnected cut is therefore possible only if the projected path
traverses some edge segment twice.
Since the boundary follows the edges in the order $1,2,3,1,2,3$,
in order to have $d\leq b/2$, a repeated traversal can occur only when the
endpoints of $I$ lie on opposite sides of the same edge band $i$.
In this case, the projected path first follows edge $i$ for a
distance $u$ to a vertex.
It then goes once around $\alpha_i$, the cycle formed by the
other two edges, and returns along edge $i$ for a distance $v$
to its endpoint.
Thus $u$ and $v$ are measured from the same vertex, as shown in
Fig.\,\ref{fig:disconnected}.
The only possible disconnected cut takes $\alpha_i$ as its closed component
and joins the two endpoint projections directly along edge $i$,
giving an open component of length $|u-v|$.
Hence
\begin{equation}
 d=a_i+u+v,
 \qquad
 a_i+|u-v|=d-2\min\{u,v\}<d
 \quad (u,v>0).
 \label{eq:theta-endpoint-lengths}
\end{equation}
The closed component contributes $a_i$ when comparing cuts.
The graph contribution to the measured length of the open
component is $|u-v|$.

For $a_i<d$, the relation $u+v=d-a_i$ allows
$0<u<d-a_i$, with $v=d-a_i-u$.
Since $d\leq b/2=a_i+y_i$, both $u$ and $v$ are less than the
edge length $y_i$.
Thus, on each side of edge $i$, the allowed positions of the
first endpoint of $I$ form an interval of boundary length
$d-a_i$.
If $a_i\geq d$, there is no such interval: the closed component
$\alpha_i$ alone has length at least $d$.
There are two intervals for each edge with $a_i<d$, one on
each side of its band, and intervals on distinct sides do not
overlap.
The fraction of endpoint positions for which a disconnected cut is shorter is the combined length of these intervals divided by $b$,
\begin{equation}
 \frac2b\sum_{i=1}^3\max\{d-a_i,0\}
 =\frac2b\sum_{i=1}^3
   \max\!\left\{y_i-\left(\frac b2-d\right),0\right\}.
 \label{eq:fixed-graph-bad-fraction}
\end{equation}

\subsection{Average over edge lengths}

Let $\overline V_{\rm PW}^{\rm rg}(b,d)$ denote the graph volume weighted by the fraction of endpoint positions at separation $d$ for which the connected cut is minimal.
The complementary fraction in eq.\,\eqref{eq:fixed-graph-bad-fraction} accounts for the rest of the volume, so with the measure in eq.\,\eqref{eq:theta-graph-unrestricted-volume} we have
\begin{align}
 V_{1,1}^{\rm rg}(b)-\overline V_{\rm PW}^{\rm rg}(b,d)
 ={}&\frac1{3b}\int_{y_i>0}dy_1\,dy_2\,dy_3\,
 \delta\!\left(y_1+y_2+y_3-\frac b2\right)\notag\\
 &\hspace{5mm}\times\sum_{i=1}^3
 \max\!\left\{y_i-\left(\frac b2-d\right),0\right\}.
 \label{eq:graph-counting-bad-volume-first}
\end{align}
The three terms contribute equally by symmetry.
The first contributes only for $y_1>b/2-d$, where $0<u<d-a_1$ spans an interval of length $d-a_1=y_1-b/2+d$.
At fixed $y_1$, the delta function fixes $y_3=b/2-y_1-y_2$, so the allowed interval for $y_2$ has length $b/2-y_1$.
Thus
\begin{align}
 V_{1,1}^{\rm rg}(b)-\overline V_{\rm PW}^{\rm rg}(b,d)
 &=\frac1b\int_{b/2-d}^{b/2}dy_1\,
   \left(y_1-\frac b2+d\right)\left(\frac b2-y_1\right)
 =\frac{d^3}{6b}.
 \label{eq:graph-counting-bad-volume}
\end{align}
The cubic dependence on $d$ in eq.\,\eqref{eq:graph-counting-bad-volume} comes from the integration range of length $d$ and the two linear factors, each proportional to $d$ at a fixed fraction of that range.
After we subtract $d^3/(6b)$ from $V_{1,1}^{\rm rg}(b)=b^2/48$, the restricted volume and its ratio of the total are
\begin{equation}
 \overline V_{\rm PW}^{\rm rg}(b,d)
 =\frac{b^2}{48}-\frac{d^3}{6b},
 \qquad
 \frac{\overline V_{\rm PW}^{\rm rg}(b,d)}{V_{1,1}^{\rm rg}(b)}
 =1-\left(\frac{2d}{b}\right)^3.
 \label{eq:graph-counting-restricted-volume}
\end{equation}
The factor $1/6$ in the measure cancels in the ratio in eq.\,\eqref{eq:graph-counting-restricted-volume}.
The graph volume and its ratio of the total agree with eqs.\,\eqref{eq:VPW-bd} and \eqref{eq:PPW-bd}.

\section{Exact genus-one calculation at finite $b$}
\label{app:finite-b-moments}

We describe some useful formula used in the main text and evaluate length expectation value at finite $b$.

Fix $b$ and write the boundary-parallel lengths $\ell_1,\ell_2$ of Sec.~\ref{subsec:resolution} in increasing order as $\ell_+,\ell_-$, as in \eqref{eq:d-exact}.
In the twist and moduli integral in \eqref{eq:Vgood-exact-main}, take $\ell_+$
as the reference length. The change on $I_{\alpha,j}$ is then a reduction
by $\ell_+-\ell_{\alpha,j}$. The radial term cancels in this difference,
so the reduction depends on the boundary-parallel lengths only through
$y=(\ell_--\ell_+)/2$, with $d$ fixed by \eqref{eq:d-exact}.
We average the length reduction with the normalized measures $d\vartheta/b$ and $dV_{\rm WP}/V_{1,1}(b)$ and write the result as
\begin{equation}
 \begin{aligned}
 \Delta(b,y)&=\ell_+-\langle L_{\mathrm{con}}\rangle_{b,\ell_+,\ell_-},\\
 bV_{1,1}(b)\,\Delta(b,y)
  &=\int_0^d a\,da\,\mathcal J(a;b,d),\qquad
 \mathcal J(a;b,d)=\int_{I_{\alpha,j}}
       (\ell_+-\ell_{\alpha,j})\,d\theta_j .
 \end{aligned}
 \label{eq:fixed-b-conditional-means}
\end{equation}
Here the integral over $I_{\alpha,j}$ uses the coordinate $\theta_j$
centered at its foot. An empty interval contributes zero. Both feet give
the same integral, and their sum leaves the measure $a\,da$ as in
\eqref{eq:Vgood-exact-main}. The upper limit follows from
\eqref{eq:PW-width-upper-bound}.

On the boundary of a nonempty interval the two cuts tie, so
$\ell_+-\ell_{\alpha,j}=a$ at $|\theta_j|=\Theta_{\rm PW}(a;b,d)$.
Inside the interval, the reduction in length exceeds $a$ by the difference between the endpoint and interior values of $\ell_{\alpha,j}$ in eq.\,\eqref{eq:pants-distance-compact}.
We integrate both terms over the interval,
\begin{equation*}
 \mathcal J=2a\Theta_{\rm PW}
 +4\int_0^{\Theta_{\rm PW}}d\theta_j\,
    \log\frac{\tanh(h/2)\cosh x_-+\cosh\Theta_{\rm PW}}
                 {\tanh(h/2)\cosh x_-+\cosh\theta_j}.
\end{equation*}
For $a<d$, the relations $b/4=x_-+d/2$ and
$\sinh(h/2)=\cosh(a/2)/\sinh(b/4)$ imply
$\cosh(a/2)\sinh x_-<\sinh(b/4)$, hence $0<\tanh(h/2)\cosh x_-<1$.
Choose $z$ on the upper unit semicircle with
$\operatorname{Re}z=\tanh(h/2)\cosh x_-$.
We write the denominator inside the logarithm in factored form using
\[
 2e^{-\theta_j}(\operatorname{Re}z+\cosh\theta_j)
 =(1+ze^{-\theta_j})(1+\bar z e^{-\theta_j})
\]
and express the interval integral in terms of dilogarithms on the principal branch,
\begin{equation}
 \begin{aligned}
 \mathcal J={}&2a\Theta_{\rm PW}
 +4\Theta_{\rm PW}\log\!\bigl[2(\operatorname{Re}z+\cosh\Theta_{\rm PW})\bigr]
 -2\Theta_{\rm PW}^{2}\\
 &-8\operatorname{Re}\!\left[
       \operatorname{Li}_2(-ze^{-\Theta_{\rm PW}})
       -\operatorname{Li}_2(-z)\right].
 \end{aligned}
 \label{eq:fixed-b-dilog}
\end{equation}
This leaves only the integral over $a$ in \eqref{eq:fixed-b-conditional-means}.

In the limit of \eqref{eq:main-restricted-volume}, with $0<d/b\leq1/2$
fixed, the integral of $d-2|\theta_j|$ over $2|\theta_j|<d-a$ is $(d^2-a^2)/2$.
After integration over $a$ with measure $a\,da$, the leading reduction satisfies
$bV_{1,1}(b)\Delta(b,y)=d^4/8+o(b^4)$. In particular,
$\Delta(b,0)/b\to3/8$ for equal boundary-parallel lengths.

\subsection{An useful formula}

In order to pass from thermal sewing in Sec.~\ref{subsec:resolution} to the open-length moment, we keep the open length $L$ of the disconnected cut fixed. Let us take the ordering $\ell_+\leq\ell_-$ of \eqref{eq:d-exact}. For either foot of the perpendicular arc, the relation between the two trumpet amplitudes and the torus integral is
\begin{equation}
 \begin{aligned}
 &\int_0^\infty db\,\mathcal{A}_b(\ell_+,\ell_-)
   \int_{-\Theta_{\rm PW}}^{\Theta_{\rm PW}}d\theta_j\,
       \delta\!\left(L-\ell_{\alpha,j}(\theta_j)\right)\\
 &\qquad=\mathbf 1_{\{L+a<\ell_+\}}\,
               \mathcal{A}_a(L,\ell_+)\mathcal{A}_a(L,\ell_-).
 \end{aligned}
 \label{eq:conditional-trumpet-product}
\end{equation}
Here $\Theta_{\rm PW}=\Theta_{\rm PW}(a;b,d)$, with $d$ fixed by $b$ and $y$. Averaging the common displacement on $B_b$ with $d\vartheta/b$ cancels the factor $b$ in the gluing measure $b\,db$. At fixed $b$, integrating over $L$ removes the delta function, leaving the interval width $2\Theta_{\rm PW}$ used in Sec.~\ref{subsec:resolution}.
With the insertion $\ell_+-L$, the same integral is $\mathcal J(a;b,d)$ in eq.\,\eqref{eq:fixed-b-conditional-means}.

To derive \eqref{eq:conditional-trumpet-product}, hold $L,a,\ell_+,\ell_-$ fixed and set
\begin{gather*}
 m=b/2,\quad r_\pm=e^{-\ell_\pm/2},\quad w=e^{-L/2},
 \quad c_a=\cosh(a/2),\\
 z_\pm=\sqrt{w^2+r_\pm^2+2wr_\pm c_a},\qquad
 G=r_+r_-\cosh m-w^2-w(r_++r_-)c_a .
\end{gather*}
We can express $\cosh\theta_j$ in terms of $m$ by eliminating $d$ between eqs.\,\eqref{eq:d-exact} and \eqref{eq:pants-distance-compact},
\[
 \cosh\theta_j=
 \frac{\cosh(m/2)\,[r_+r_-(\cosh m-1)-w(r_++r_-)c_a]}
      {w\sqrt{r_+^2+r_-^2+2r_+r_-\cosh m}\,
         \sqrt{\sinh^2(m/2)+c_a^2}} .
\]
The condition $\cosh\theta_j\geq1$ selects $G\geq z_+z_-$. Since $G$ increases with $m$, the allowed range is parametrized by $G=z_+z_-\cosh u$ with $0\leq u<\infty$. At $u=0$ the two roots for $\theta_j$ coincide. For $L+a<\ell_+$ both roots lie in the integration interval. Their combined Jacobian is twice that of the positive root,
\[
 2\left.\frac{\partial\theta_j}{\partial L}\right|_m
   =\frac{r_+r_-\sinh m}{\sqrt{G^2-z_+^2z_-^2}}
   =\left.\frac{\partial u}{\partial m}\right|_L .
\]
Using $db=2\,dm$ and the Bessel representation \eqref{eq:elementary-gluing-amplitude}, the left-hand side of \eqref{eq:conditional-trumpet-product} becomes
\[
 4\int_0^\infty du\,
 K_0\!\left(2\sqrt{z_+^2+z_-^2+2z_+z_-\cosh u}\right)
 =4K_0(2z_+)K_0(2z_-).
\]
The equality follows by writing each $2K_0(x)$ on the right as $\int_{\mathbb R}e^{-x\cosh v}\,dv$ and integrating over a common translation at fixed difference $u$ of the two variables. The product is precisely $\mathcal{A}_a(L,\ell_+)\mathcal{A}_a(L,\ell_-)$. For $L+a>\ell_+$ the interval contains no root, and the equality case does not affect the length integral.

\subsection{Length expectation value at finite $b$}
To obtain the expectation value at fixed $E,t$, write the energies in \eqref{eq:connected-microcanonical-mean} as $E_1=E+\omega/2$ and $E_2=E-\omega/2$. In the displayed ordering of that equation the handle amplitude pairs $E_1$ with $\ell_-$ and the disk pairs $E_2$ with $\ell_+$. At fixed $y$ we have $\ell_-=\ell_++2y$. We introduce a source $s$ for $\ell_+$ in the exact boundary integral,
\begin{equation}
 \mathcal K_s(b,y,\omega)=\int_{\mathbb R}d\ell_+\,
 e^{-s\ell_+}\mathcal{A}_b(\ell_+,\ell_++2y)\,
 u_{E_2}(\ell_+)u_{E_1}(\ell_++2y).
 \label{eq:finite-b-source}
\end{equation}
The conditional expectation value from \eqref{eq:fixed-b-conditional-means} is $\ell_+-\Delta(b,y)$, so the insertion is $-\partial_s-\Delta(b,y)$.
After we subtract the disk expectation value as in eq.\,\eqref{eq:connected-microcanonical-mean}, the genus-one correction is
\begin{align}
 \delta\langle L_{\mathrm{con}}\rangle_1
 ={}&\frac{4e^{-2S_0}}{\rho_0(E)}\,\operatorname{Re}
 \int_{-2E}^{2E}d\omega\,e^{-it\omega}\rho_0(E_1)\rho_0(E_2)
 \int_0^\infty b\,db\,V_{1,1}(b)\notag\\*
 &\quad\times\int_0^\infty dy\,
 \left.\bigl(-\partial_s-\Delta(b,y)-\langle L_{\mathrm{con}}\rangle_0\bigr)
                \mathcal K_s(b,y,\omega)\right|_{s=0^+}.
 \label{eq:finite-b-spectral-mean}
\end{align}
The factor of four combines the Jacobian $d\ell_+\,d\ell_-=2\,d\ell_+\,dy$ with the contribution from the reverse ordering, which is the complex conjugate after integration over $\omega$. The source limit in \eqref{eq:finite-b-spectral-mean} is understood with the thermal prescription of \eqref{eq:disconnected-microcanonical-mean}. One first integrates the boundary energies with weight $e^{-\beta(E_1+E_2)/2}$ at $\beta>0$, then removes the source and performs the gluing integrals. Inverse Laplace transformation in $\beta$ fixes the same mean energy in the unnormalized moment and in the partition function. With unit insertion, the fixed-energy weight per unit $b$ follows by inverse Laplace transformation of the thermal trumpet in \eqref{eq:bulk-cap-sewing-check-finite-b},
\[
 \frac{e^{-2S_0}}{\rho_0(E)}\, bV_{1,1}(b)
 \frac{\cos(b\sqrt E)}{2\pi\sqrt E}.
\]
This expression includes the genus-one weight relative to the disk.

For an explicit evaluation of \eqref{eq:finite-b-source}, set $v=e^{-y}$, $c_b^2=1+v^2+2v\cosh(b/2)$ with $c_b>0$, and $\nu_j=2i\sqrt{E_j}$ for $j=1,2$.
In the variable $x=2e^{-\ell_+/2}$, the kernel takes the form
\[
 \mathcal K_s=32\,2^{-2s}\int_0^\infty x^{2s-1}
 K_{\nu_2}(x)K_{\nu_1}(vx)K_0(c_bx)\,dx .
\]
We expand each $K_{\nu_j}$ in $I_{\pm\nu_j}$ and integrate the series term by term against $K_0(c_bx)$.
The resulting double series are Appell functions $F_4$,
\begin{align}
 \mathcal K_s={}&
 \frac{2\pi^2}{\sin(\pi\nu_2)\sin(\pi\nu_1)}
 \sum_{\sigma,\tau=\pm1}
 \frac{\sigma\tau\,v^{\tau\nu_1}
 c_b^{-2s-\sigma\nu_2-\tau\nu_1}
 \Gamma\!\left(s+\frac{\sigma\nu_2+\tau\nu_1}{2}\right)^2}
 {\Gamma(1+\sigma\nu_2)\Gamma(1+\tau\nu_1)}\notag\\*
 &\quad\times
 F_4\!\left(s+\frac{\sigma\nu_2+\tau\nu_1}{2},
 s+\frac{\sigma\nu_2+\tau\nu_1}{2};
 1+\sigma\nu_2,1+\tau\nu_1;c_b^{-2},v^2c_b^{-2}\right).
 \label{eq:finite-b-appell}
\end{align}
For $b>0$ and finite $y$, $(1+v)/c_b<1$ ensures convergence of the Appell series, while $\operatorname{Re}s>0$ ensures convergence of the Mellin integral at the origin. At $b=0$ one can use the Bessel integral directly. At $E_j=0$ the four terms are combined before taking $\nu_j\to0$.

\bibliographystyle{JHEP}
\bibliography{Main}
\end{document}